\documentclass[aps,prl,10pt,twocolumn,floatfix,superscriptaddress,
               nobibnotes,longbibliography]{revtex4-2}
\usepackage{amsmath,amssymb,amsthm,bm,graphicx,booktabs,xcolor}
\usepackage[colorlinks=true,allcolors=blue!55!black]{hyperref}
\graphicspath{{./}}
\hypersetup{pdftitle={Theta-cache: Breaking the logarithmic T-count barrier with reusable catalysts}}

\newtheorem{theorem}{Theorem}
\newtheorem{lemma}{Lemma}

\newcommand{\eps}{\varepsilon}
\newcommand{\ket}[1]{|#1\rangle}
\newcommand{\bra}[1]{\langle #1|}
\newcommand{\Tcat}{T_{\mathrm{cat}}}
\newcommand{\lb}{\log_2(1/\eps)}
\newcommand{\Aw}{A}
\newcommand{\Ar}{\widetilde{A}}

\newcommand{\SMNoisyCatalyst}{S3}
\newcommand{\certRadius}{\ensuremath{6.96\times10^{-8}}}

\newcommand{\certRadiusEleven}{\ensuremath{1.79\times10^{-9}}}

\newcommand{\conceptErr}{\ensuremath{1.3\times10^{-9}}}

\begin{document}

\title{Theta-cache: Breaking the logarithmic \texorpdfstring{$T$}{T}-count barrier with reusable catalysts}

\author{Si-Yuan Chen}
\affiliation{Institute of Physics, Chinese Academy of Sciences, Beijing 100190, China}
\affiliation{Hefei National Research Center for Physical Sciences at the Microscale and School of Physical Sciences, University of Science and Technology of China, Hefei 230026, China}
\affiliation{Shanghai Research Center for Quantum Science and CAS Center for Excellence in Quantum Information and Quantum Physics, University of Science and Technology of China, Shanghai 201315, China}
\affiliation{Hefei National Laboratory, University of Science and Technology of China, Hefei 230088, China}
\author{Hong-Ye Hu}
\email[Corresponding author: ]{hongyehu@iphy.ac.cn}
\affiliation{Institute of Physics, Chinese Academy of Sciences, Beijing 100190, China}

\date{\today}

\begin{abstract}
Implementing arbitrary rotations on a fault-tolerant quantum computer is expensive, because each one must be synthesized from many $T$ gates. Compiled without memory, a rotation of accuracy $\varepsilon$ requires $\Omega(\log1/\varepsilon)$ $T$ gates. However, many quantum algorithms, such as quantum simulation, use the same few rotation angles many thousands of times. Classical computers exploit such repetition by caching: an expensive computation is done once, and its result is stored and reused. Here we bring this idea to quantum compilation with the $\theta$-cache: a small catalyst state that is prepared once per angle, borrowed by every rotation through that angle, and returned intact. We prove that, with the assistance of this catalyst, unitary circuits need only $O(\sqrt{\log1/\varepsilon})$ $T$ gates per rotation, and a matching lower bound shows that this scaling is optimal. In practice, eleven $T$ gates and a catalyst of at most five qubits synthesize any rotation with a compilation error below $2\times10^{-9}$. The $\theta$-cache shows that reusable quantum memory can reduce the $T$-gate cost of compiled circuits, opening a new pathway for quantum compilation.

\end{abstract}

\maketitle

\emph{Introduction.---}Fault-tolerant quantum computers implement Clifford gates at low cost, for example by lattice surgery~\cite{Horsman2012,Erhard2021,Cohen2022,Lin2026}, transversal gates~\cite{Shor1996,Bluvstein2024,RyanAnderson2024,Zhou2025} or homological measurement~\cite{Ide2025}. By the Gottesman--Knill theorem, however, circuits of Clifford gates alone can be simulated efficiently on a classical computer~\cite{Gottesman1999,AaronsonGottesman2004}. Universal quantum computation needs a non-Clifford gate in addition, commonly the $T$ gate~\cite{Boykin2000,BravyiKitaev2005}. Each $T$ gate is realized by gate teleportation and consumes one magic state~\cite{GottesmanChuang1999,BravyiKitaev2005}, which has to be distilled~\cite{BravyiKitaev2005,BravyiHaah2012,Litinski2019magic,Wills2025} or cultivated~\cite{Gidney2024,Chen2026,Rosenfeld2026} at considerable cost. The number of $T$ gates, the $T$-count, is therefore a standard measure of the cost of a quantum algorithm.

\begin{figure*}[t]
\includegraphics[width=\textwidth]{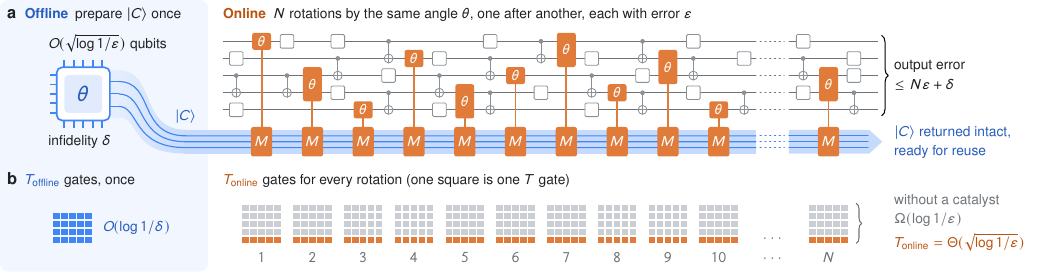}
\caption{Offline and online cost of the $\theta$-cache. (a)~A catalyst $\ket C$ (blue), prepared once with infidelity $\delta$, serves $N$ rotations $e^{i\theta Q}$ about Pauli strings $Q$ (orange). Each is performed by a circuit $M$ that returns $\ket C$. The output error is a trace distance. (b)~$T$ gates, drawn schematically as squares. $T_{\mathrm{online}}$ is the $T$-count of $M$, and $T_{\mathrm{offline}}$ the $T$-count of preparing $\ket C$, both for the construction of Theorem~\ref{thm:all}.}
\label{fig:cache}
\end{figure*}

Many algorithms, such as Trotterized simulation~\cite{Lloyd1996,Childs2018,Kivlichan2020} and amplitude estimation~\cite{Brassard2002,Montanaro2015}, are built from rotations $e^{i\theta Q}$ about Pauli strings $Q$. Clifford gates reduce each of them to the single-qubit rotation $P(\theta)=e^{i\theta Z}$, so compiling $P(\theta)$ into Clifford and $T$ gates is a central task of fault-tolerant quantum computing. A generic angle can only be approximated with a discrete gate set. The Solovay--Kitaev theorem guarantees accuracy $\eps$ with a number of gates polylogarithmic in $1/\eps$~\cite{Kitaev1997}, and a counting argument shows that $\Omega(\lb)$ gates are necessary~\cite{Harrow2002}. Without ancillas, the same scaling holds for the number of $T$ gates alone~\cite{Selinger2015}. Ancilla-free synthesis reaches accuracy $\eps$ with about $3\lb$ $T$ gates~\cite{RossSelinger2016}. Measurement, fallback and mixing reduce the average count~\cite{BRS2015,Campbell2017,Hastings2017,Kliuchnikov2023}, but every protocol that starts from stabilizer states still needs $\Omega(\lb)$ $T$ gates for a single rotation~\cite{Beverland2020,Gosset2026}. The logarithmic cost of precision is therefore regarded as fundamental.

This bound applies to a rotation that is compiled from scratch, with all ancillas starting in stabilizer states. Many algorithms, however, use the same few angles many thousands of times. Classical computers handle such repetition with a cache, where a result is computed once, stored, and read whenever it is needed. Modern large language models also rely on similar techniques, such as the key-value (KV) cache, to generate text efficiently~\cite{Kwon2023}. Reading leaves a classical cache unchanged, whereas a quantum state is usually consumed when it is used, like the magic state behind each $T$ gate. A quantum cache must therefore hold a state that every use returns intact. Such a state is called a \emph{catalyst}. In this Letter, we propose an architecture called the \mbox{\emph{$\theta$-cache}}, in which a catalyst state $\ket C$ is prepared once for the angle $\theta$ and borrowed by every rotation through $\theta$ (Fig.~\ref{fig:cache}(a)). As in classical caching, a cost paid once offline lowers the online cost of every rotation. We show that this catalytic synthesis breaks the logarithmic barrier of $T$-gate synthesis. By proving matching upper and lower bounds, we establish that the online cost with unitary circuits is only $\Theta(\sqrt{\log1/\eps})$ $T$ gates per rotation.

The $\theta$-cache is built on \emph{catalytic synthesis}. A unitary Clifford+$T$ circuit $M$ and ancilla qubits in the state $\ket C$ synthesize $P(\theta)$ to accuracy $\eps$ if there is a unitary $\widetilde U$ with $\min_{\phi\in\mathbb R}\|\widetilde U-e^{i\phi}P(\theta)\|\le\eps$ such that, for every $\ket\psi$,
\begin{equation}
M\bigl(\ket{\psi}\otimes\ket{C}\bigr)=\bigl(\widetilde U\ket{\psi}\bigr)\otimes\ket{C}.
\label{eq:catsyn}
\end{equation}
The catalyst returns to its initial state, ready for the next rotation. Since $\ket C$ need not be a stabilizer state, the logarithmic lower bound does not apply.
The cost now has two parts. The online cost $T_{\mathrm{online}}$, the $T$-count of $M$, is paid for every rotation. The offline cost $T_{\mathrm{offline}}(\delta)$, the $T$-count of preparing $\ket C$ with infidelity $\delta$, is paid only once. Over $N$ rotations, each therefore costs $T_{\mathrm{online}}+T_{\mathrm{offline}}(\delta)/N$ $T$ gates on average, which approaches $T_{\mathrm{online}}$ as $N$ grows. In the construction that attains the optimal scaling (Theorem~\ref{thm:all}), the offline cost is only $O(\log(1/\delta))$ and does not depend on $\eps$. The imperfect preparation adds at most $\delta$ to the total error, however many rotations use the catalyst (Fig.~\ref{fig:cache} and Theorem~\ref{thm:error}).

Catalysis was first studied for entanglement, where a borrowed entangled state enables a transformation and is returned intact~\cite{JonathanPlenio1999}. The idea was later extended to magic states~\cite{Campbell2011} and is now a standard tool of fault-tolerant quantum computing, both for preparing magic states~\cite{GidneyFowler2019} and for synthesizing gates and rotations~\cite{Gidney2018,Amy2023}. Recent catalytic circuits perform a rotation in constant $T$-depth~\cite{Kim2026,KimLaakkonen2025} or with about half of the average $T$-count of catalyst-free synthesis~\cite{Motlagh2026}. In these circuits, however, the $T$-count of a generic rotation still grows as $\log(1/\eps)$, a scaling described as asymptotically optimal~\cite{KimLaakkonen2025}. With measurement and feedforward, $N$ rotations can be compiled with $O(N)$ $T$ gates to a total error of $1/\mathrm{poly}(N)$~\cite{Zhang2026}. This leaves open how far a catalyst can reduce the $T$-count of unitary circuits.

\begin{figure}[t]
\includegraphics[width=\columnwidth]{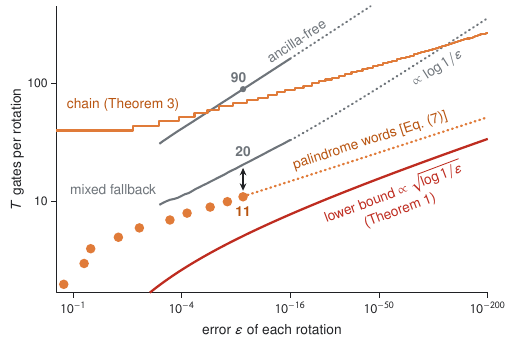}
\caption{$T$ gates per rotation against accuracy. The axes are logarithmic in the $T$-count and in $\log1/\eps$, so power laws become straight lines. Dots: palindrome words, certified for the worst angle. Steps: chain with the best $s$ and $L$. Gray: mean counts without a catalyst, for ancilla-free synthesis~\cite{RossSelinger2016} and for mixed fallback synthesis, the best published method (data from Ref.~\cite{Kliuchnikov2023}). At $\eps=\certRadiusEleven$, the palindrome words need 11 $T$ gates, compared with 90 and 20 without a catalyst. Near $\eps=10^{-2}$, mixed fallback synthesis meets the palindrome words. Dotted lines extrapolate the gray lines and, for the palindrome words, the fit $2\sqrt{\lb}+0.3$. The lower bound holds for unitary catalytic circuits.}
\label{fig:tcount}
\end{figure}

With unitary circuits alone, the $\theta$-cache reduces the logarithm to its square root. Let $\Tcat(\eps)$ be the smallest $T_{\mathrm{online}}$ that suffices for every angle at accuracy $\eps$, where $M$ and $\ket C$ may depend on the angle. We prove
\begin{equation}
\sqrt{2\lb}-5/2 <\Tcat(\eps)\le 4\sqrt{6\lb}+36 ,
\label{eq:main}
\end{equation}
for all $\eps<1$ (Theorems~\ref{thm:lower} and~\ref{thm:all}), and hence $\Tcat(\eps)=\Theta(\sqrt{\log1/\eps})$. The advantage is not only asymptotic. With 11 $T$ gates and a catalyst of at most 5 qubits, every rotation can be synthesized to an error below \certRadiusEleven. Mixed fallback synthesis~\cite{Kliuchnikov2023}, the best published method without catalysts, needs 20 $T$ gates on average for the same error (Eq.~\eqref{eq:upper} and Fig.~\ref{fig:tcount}).

\begin{figure*}[t]
\includegraphics[width=\textwidth]{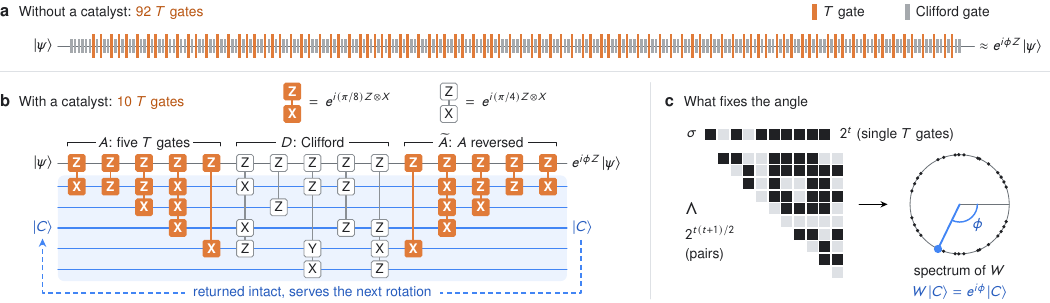}
\caption{One rotation without and with a catalyst. (a)~Ancilla-free synthesis~\cite{RossSelinger2016} of $e^{i\phi Z}$, $\phi=1/3-3\pi/4$, at accuracy \conceptErr. (b)~Catalytic circuit for the same rotation and accuracy. Each column is a rotation $e^{i\gamma_jZ\otimes Q_j}$ [Eq.~\eqref{eq:word}] about the Pauli operator spelled by its boxes. (c)~The counting of Theorem~\ref{thm:lower} for this circuit. Dark squares mark the $T$-gate axes that anticommute with $X\otimes I$ ($\sigma$) and the pairs of operators $P_1,\dots,P_{t+1}$ that anticommute ($\Lambda$, Methods). Together with one of four phases, they limit the eigenvalues of $K$ to at most $2^{t+1}$ numbers. For this circuit, these eigenvalues are $\lambda^{\pm2}$ for the eigenvalues $\lambda$ of $W$ (dots), of which $\ket C$ selects $e^{i\phi}$.}
\label{fig:concept}
\end{figure*}

The square root has a simple origin. A catalytic circuit with $t$ $T$ gates imprints on the data an eigenphase of a product of Pauli rotations, whose axes are set by these gates. The possible eigenphases are governed by which pairs of axes commute and which anticommute (Fig.~\ref{fig:concept}). Since there are about $t^2/2$ pairs, such circuits can reach $2^{O(t^2)}$ angles, whereas without a catalyst they reach only $2^{O(t)}$. Covering all angles at accuracy $\eps$ takes about $1/\eps$ of them, which requires $t$ to grow only as $\sqrt{\log1/\eps}$ instead of $\log1/\eps$. The commutation relations of the gates thus become a store of precision, and the catalyst makes it accessible.

\emph{Bounding the catalytic power.---}We begin with the lower bound in Eq.~\eqref{eq:main}, which limits how much any catalyst can help. A catalyst could be arbitrarily large and tailored to each target angle, so one might expect it to supply any angle at arbitrarily small online cost. However, the catalyst must be returned intact. This condition alone implies that the circuit $M$ fixes the set of available angles, and the catalyst only selects one of them. To state this precisely, recall from Eq.~\eqref{eq:catsyn} that $M$ acts jointly on the data qubit and the catalyst register. Let $X\otimes I$ be the operator that applies the Pauli operator $X$ to the data qubit and the identity to the catalyst register.
\begin{lemma}\label{lem:spectrum}
If $M$ and a catalyst $\ket C$ of any size synthesize $P(\theta)$ to accuracy $\eps$, then $e^{2i\theta}$ and $e^{-2i\theta}$ both lie within distance $2\eps$ of the spectrum of
\begin{equation}
    K=M\,(X\otimes I)\,M^\dagger\,(X\otimes I) .
\label{eq:K}
\end{equation}
\end{lemma}
Like $M$, the operator $K$ acts on both the data qubit and the catalyst register. For $\eps=0$ the lemma can be checked directly: $X\otimes I$ flips the data qubit, so that $M^\dagger$ acts on $\ket1\otimes\ket C$ and $M$ on $\ket0\otimes\ket C$. Each contributes a phase $e^{i\theta}$, which gives $K(\ket0\otimes\ket C)=e^{2i\theta}\ket0\otimes\ket C$. Thus $\ket0\otimes\ket C$ is an eigenstate of $K$ with eigenvalue $e^{2i\theta}$, whatever the catalyst. Since $K$ depends only on the circuit $M$, the angles that $M$ can synthesize are limited to those for which $e^{2i\theta}$ is an eigenvalue of $K$. If $M$ contains only a few $T$ gates, the eigenvalues that $K$ can have are quite restricted.
\begin{theorem}\label{thm:lower}
Consider all unitary Clifford+$T$ circuits $M$ with at most $t$ $T$ gates, on any number of qubits. The spectra of all the corresponding operators $K$ together contain at most $2^{t^2/2+5t/2+3}$ distinct numbers. Hence, for every $\eps<1$ and catalysts of any size,
\begin{equation*}
    \Tcat(\eps)>\sqrt{2\lb}-5/2 .
\end{equation*}
\end{theorem}

The proofs are given in the Methods. 
Up to a change of basis, $K$ is a product of rotations about $t$ Pauli axes, one for each $T$ gate.
Surprisingly, its eigenvalues depend only on the anticommutation relations of those Pauli operators, while the size of the circuit $M$ plays no role.
The $t(t+1)/2$ entries of $\Lambda$ then give the quadratic exponent (Fig.~\ref{fig:concept}(c)).

The bound on $\Tcat$ follows by counting. By Lemma~\ref{lem:spectrum}, $e^{2i\theta}$ must lie within $2\eps$ of one of these numbers. Each of them serves at most a fraction $\eps$ of all angles, so all angles are reached only if $2^{t^2/2+5t/2+3}\,\eps\ge1$. Without a catalyst, the rotation is instead set by matrix elements in $\mathbb Z[1/\sqrt2,i]$ with denominators bounded by $2^{O(t)}$, which leaves only $2^{O(t)}$ angles (S1, Supplemental Material (SM)~\cite{SM}).

\emph{Practical circuits from palindromes.---}We now construct circuits that realize the square-root scaling. In this section, we give short circuits for practical accuracies, and in the next section, we prove the scaling for arbitrary accuracy. Up to Clifford gates, a $T$ gate is a rotation $e^{i(\pi/8)P}$ about a Pauli operator $P$, and $e^{i(\pi/4)P}$ is itself Clifford~\cite{Gosset2014,Litinski2019}. We build the circuit from these rotations,
\begin{equation}
M=\prod_{j=1}^{m}e^{i\gamma_j Z\otimes Q_j},\qquad W=\prod_{j=1}^{m}e^{i\gamma_j Q_j},
\label{eq:word}
\end{equation}
with $Z$ acting on the data qubit, signed Pauli operators $Q_j$ acting on the catalyst register, and $\gamma_j\in\{\pi/8,\pi/4\}$. The $T$-count $t$ is the number of rotations with $\gamma_j=\pi/8$. If the data qubit is in $\ket0$, $M$ applies $W$ to the register. If it is in $\ket1$, $M$ applies the same rotations in the same order, but with the opposite angles $-\gamma_j$. The inverse $W^{-1}$ also has the opposite angles, but its rotations run in reverse order. The two agree if the sequence of rotations reads the same forward and backward. We therefore choose $W$ to be a \emph{palindrome word}:
\begin{equation}
    W=\Aw\,D\,\Ar,\quad \Aw=\prod_{j=1}^{\lfloor t/2\rfloor}e^{i\frac\pi8Q_j},\quad D=\prod_{i}e^{i\frac{\pi}{4}P_i},
    \label{eq:centred}
\end{equation}
where $\Ar$ is $\Aw$ in reverse order. The rotations in the \emph{centre word} $D$ commute with one another, so their order does not matter. For even $t$, $D$ is a Clifford gate; for odd $t$, it contains one additional rotation by $\pi/8$ that commutes with the others. The circuit $M$ thus applies $W$ if the data qubit is in $\ket0$ and $W^{-1}$ if it is in $\ket1$. If the catalyst is an eigenstate, $W\ket C=e^{i\phi}\ket C$, it contributes the phase $e^{i\phi}$ in the first case and $e^{-i\phi}$ in the second. Hence
\begin{equation}
M\bigl(\ket{\psi}\otimes\ket{C}\bigr)=\bigl(e^{i\phi Z}\ket{\psi}\bigr)\otimes\ket{C} .
\label{eq:cat}
\end{equation}
The data qubit is rotated by the eigenphase $\phi$ of $W$, and the catalyst is returned intact.

By the same argument as for Theorem~\ref{thm:lower}, the eigenvalues that $W$ can have depend only on the signs of the Pauli operators $Q_j$ and $P_i$ and on which of them anticommute. We enumerate $2^{\lfloor t^2/4\rfloor}$ choices of commutation parameters (S2, SM~\cite{SM}) and diagonalize the corresponding words for $t\leq 11$. The resulting angles are dense enough to guarantee
\begin{equation}
\Tcat(\eps)<2\sqrt{\lb}+\tfrac32\quad\text{for all }\eps\ge\certRadiusEleven,
\label{eq:upper}
\end{equation}
with at most 11 $T$ gates and catalysts of at most 5 qubits. The proof of Eq.~\eqref{eq:upper} is computer assisted (S2, SM~\cite{SM}), but the circuits themselves are explicit and simple. Figure~\ref{fig:concept}(b) shows an example. It consists of 10 $T$ gates and Clifford gates on the data qubit and a five-qubit catalyst, and its error for the angle chosen there is \conceptErr. Ancilla-free synthesis needs 92 $T$ gates for the same angle and accuracy (Fig.~\ref{fig:concept}(a)).

Figure~\ref{fig:tcount} compares these circuits with catalyst-free synthesis, and their advantage grows with the precision. At an error of \certRadiusEleven, a catalytic rotation takes 11 $T$ gates, compared with 20 on average for mixed fallback synthesis~\cite{Kliuchnikov2023} and 90 for ancilla-free synthesis. The catalytic count holds for every angle, not only on average, and requires no measurement. The offline cost $T_{\mathrm{offline}}(\delta)$ is paid only once. The infidelity $\delta$ of the catalyst also enters the total error only once, however often the catalyst is used.
\begin{theorem}\label{thm:error}
Suppose that $M$ and a catalyst $\ket C$ synthesize $P(\theta)$ to accuracy $\eps$. Let $V=B_NP(\theta)\cdots B_1P(\theta)B_0$ with arbitrary unitaries $B_k$ on the data. If every $P(\theta)$ in $V$ is replaced by $M$ with one shared catalyst, prepared in a state $\rho_C$ with infidelity $1-\bra C\rho_C\ket C\le\delta$, then the resulting channel $\mathcal E$ on the data satisfies
\begin{equation*}
    \tfrac12\bigl\|\mathcal E(\rho)-V\rho V^\dagger\bigr\|_1\le N\eps+\delta
\end{equation*}
for every input state $\rho$, where $\|\cdot\|_1$ is the trace norm.
\end{theorem}
The proof is given in the SM~\cite{SM} (S1, Lemma~\SMNoisyCatalyst). The left-hand side is the trace distance between the actual and the ideal output. The synthesis errors of the $N$ rotations add up to at most $N\eps$, but the error of the catalyst does not grow with $N$. With probability $1-\delta$, the imperfect catalyst acts as the ideal one in all $N$ rotations. The infidelity $\delta$ is therefore set by the error budget of the whole computation, not by the accuracy $\eps$ of a single rotation. For $\delta=10^{-4}$ and $\eps=\certRadius$, where 10 $T$ gates suffice for every rotation, the preparation is repaid after about 160 rotations compared with mixed fallback synthesis at the same accuracy per rotation (S2, SM~\cite{SM}).

\emph{Optimal scaling from a tight-binding chain.---}The palindrome words are found by enumeration, which limits the accuracy they can reach. We now give an explicit construction for every accuracy, whose $T$-count matches the lower bound in Eq.~\eqref{eq:main} up to a constant factor (see SM~\cite{SM} for details). As before, $M$ applies a unitary $W$ or its inverse, depending on the data qubit, and rotates the data qubit by an eigenphase of $W$ (Eq.~\eqref{eq:cat}). Instead of searching for a $W$ with the desired eigenphase, we now design it through the eigenvalue of a Hamiltonian $H$. For this, we embed $H$ as a block in a larger matrix $S$ that is both Hermitian and unitary, and define
\begin{equation}
    W=SR,\qquad S=\begin{pmatrix}H&*\\ *&*\end{pmatrix},\qquad R=\begin{pmatrix}I&0\\0&-I\end{pmatrix},
    \label{eq:walk}
\end{equation}
where the blocks marked $*$ complete $H$ to a unitary matrix. Such an $S$ is called a block encoding of $H$~\cite{LowChuang2019} and exists whenever $\|H\|\le1$. Every eigenvalue $\lambda$ of $H$ then gives $W$ the eigenphases $\pm\arccos\lambda$~\cite{LowChuang2019}, so that $M$ performs the rotation $P(\arcsin\lambda)$ up to a Clifford gate. We therefore need a Hamiltonian with an eigenvalue close to the sine of the target angle, for which $S$ takes only a few $T$ gates.

A particle hopping on a short chain of $L$ sites has both properties. Its Hamiltonian is
\begin{equation}
    H=\sum_{j=0}^{L-1}d_j\ket j\!\bra j+2^{-s}\sum_{j=0}^{L-2}\bigl(\ket j\!\bra{j+1}+\ket{j+1}\!\bra j\bigr),
    \label{eq:chain}
\end{equation}
where the site energies $d_j$ are multiples of $4^{-s}$. Up to Clifford gates, the target is $P(\beta)$ with $0\le\beta\le\pi/8$. A continued fraction fixes the $d_j$ one after another such that the largest eigenvalue $\lambda$ of $H$ approaches $\sin\beta$ from below. Each site adds at least $2(s-2)$ bits to the accuracy, so that $0<\sin\beta-\lambda<\eps$ if $2(s-2)L\ge\lb$.

The accuracy is thus set by the product of $s-2$ and $L$, whereas the $T$-count grows only with their sum. The reason is that all site energies are built from the same powers of two and differ only in the signs in front of them. The powers of two are prepared once for all sites, with $12s$ $T$ gates in total. The signs, which carry the angle, are Clifford gates and cost nothing. The hopping takes four $T$ gates for each of the $L-1$ bonds, and $R$ is a Clifford gate even when it is controlled by the data qubit. Therefore
\begin{equation}
t\le12s+4(L-1).
\label{eq:perimeter}
\end{equation}
The two terms are balanced by
\begin{equation}
    s=\biggl\lceil\sqrt{\frac{\lb}{6}}\,\biggr\rceil+2,\qquad L=\biggl\lceil\frac{\lb}{2(s-2)}\biggr\rceil ,
    \label{eq:chain-size}
\end{equation}
which gives the following result.

\begin{theorem}\label{thm:all}
For every angle $\theta$ and every $\eps<1$, there are a unitary Clifford+$T$ circuit with at most $4\sqrt{6\lb}+36$ $T$ gates and a catalyst that synthesize $P(\theta)$ to accuracy $\eps$. With the lower bound in Eq.~\eqref{eq:main}, $\Tcat(\eps)=\Theta(\sqrt{\log1/\eps})$.
\end{theorem}

The catalyst is the eigenstate of $W$ that belongs to $\lambda$. It is obtained from the top eigenstate of the chain, which is gapped and localized at one end. The catalyst can therefore be prepared with infidelity $\delta$ at an offline cost of $T_{\mathrm{offline}}(\delta)=O(\log(1/\delta))$, which does not depend on $\eps$ and requires no measurement (see SM~\cite{SM} for details). The constants of both costs have not been optimized, and we leave this to future work. At practical accuracies, the palindrome words need far fewer $T$ gates (Fig.~\ref{fig:tcount}).

\emph{Quantum simulation with a $\theta$-cache.---}The $\theta$-cache pays off when one known angle is used many times. The data operator $Z$ in Eq.~\eqref{eq:word} can be replaced by any Pauli string, so a simulation needs only one catalyst per distinct magnitude of the coefficients (see SM~\cite{SM} for details). In the Trotterized two-dimensional Ising model in a transverse field, for example, all interaction terms share one angle and all field terms another, so two catalysts, of three and five qubits, serve every rotation. On a $10\times10$ lattice, $10^3$ steps contain $2.8\times10^5$ rotations, and each of them takes 10 $T$ gates instead of 20 at an error of $3.6\times10^{-9}$. An infidelity of $10^{-4}$ is sufficient for each catalyst, because it enters the total error only once. Together with the synthesis errors of all rotations, the total error relative to the Trotter circuit then stays below $10^{-3}$.

\begin{figure}[h!]
\includegraphics[width=\columnwidth]{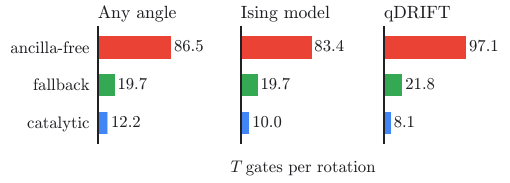}
\caption{$T$ gates of three tasks at equal total error. The catalytic bars include the preparation of the catalysts (light blue). Ancilla-free: gridsynth~\cite{RossSelinger2016} for the Ising model, otherwise the mean fit of Ref.~\cite{Kliuchnikov2023}. Fallback: mean count of mixed fallback synthesis~\cite{Kliuchnikov2023}.}
\label{fig:gains}
\end{figure}

The $\theta$-cache also works well with randomized product formulas, which extend it to Hamiltonians with many different coefficients $h_j$. In qDRIFT~\cite{Campbell2019}, each step applies a rotation $e^{\pm i\tau P_j}$ about one Pauli string $P_j$ of the Hamiltonian, drawn at random with a probability proportional to $|h_j|$. The coefficients thus determine how often each term is drawn, while the angle $\tau$ is the same for all terms. A single catalyst therefore serves the simulation of any Hamiltonian. The accuracy of the formula only sets an upper limit on $\tau$, so we can set $\tau$ to one of the angles that the palindrome words provide. The angle then need not be approximated, which leaves only the error of the product formula itself and the infidelity of the catalyst. With 7 to 10 $T$ gates per rotation, the total $T$-count is about a third of that with mixed fallback synthesis (Fig.~\ref{fig:gains} in the Methods).

\emph{Discussion.---}Inspired by caching in classical computing, we have shown that a quantum cache can reduce the online cost of compiling quantum circuits. The $\theta$-cache holds a catalyst for a rotation angle, and every rotation through this angle borrows the catalyst and returns it intact. For rotations performed one after another by unitary circuits, this reduces the online cost from $\Theta(\log1/\eps)$ to $\Theta(\sqrt{\log1/\eps})$ $T$ gates per rotation. The precision is stored in the arrangement of the $T$ gates. Up to Clifford gates, they are rotations about Pauli axes, and the pattern of commuting and anticommuting axes determines which angles the catalyst can select.

Several questions remain open. The palindrome words are at present found by enumeration. An algorithm that constructs them directly, as number-theoretic synthesis does for ancilla-free circuits~\cite{RossSelinger2016}, could extend their small constant to every accuracy. The optimal constant of the square-root scaling is also unknown and lies between $\sqrt2$ and $4\sqrt6$. The tight-binding chain, which constructively establishes the upper bound for arbitrary $\eps$, is not optimized, and it would be interesting to further reduce its overhead. Finally, rotations are only one of the operations that quantum algorithms repeat many times, and caches for other operations remain to be found.

\emph{Acknowledgments.---}We are grateful for the useful discussions with Daniel K.~Mark, Yingfei Gu, Harry Hengyun Zhou, Chen Zhao, and Ming-Cheng Chen. We acknowledge the assistance of AI in the proofs. This work is supported by the National Natural Science Foundation of China (Grant No.~T2650216).

\nocite{Lempel1975,BloteDeng2002,pygridsynth,Babbush2018,yang_2026_memory}
\bibliography{references}

\pdfbookmark[1]{Methods}{methods}
\vspace{1.5em}
\begin{center}\textbf{\large Methods}\end{center}

\pdfbookmark[2]{Proof of Lemma 1 and Theorem 1}{methods.proof}
\emph{Proof of Lemma~\ref{lem:spectrum} and Theorem~\ref{thm:lower}.---}Write $M=C_0R_1\cdots R_t$ with $R_j=e^{i(\pi/8)P_j}$, where $C_0$ is a Clifford gate and the $P_j$ are signed Pauli operators on the data qubit and the catalyst register (a global phase of $M$ plays no role). We use the shorthand $X_d=X\otimes I$, so that Eq.~\eqref{eq:K} reads $K=MX_dM^\dagger X_d$, and omit the symbol $\otimes$ between states. If $M$ and $\ket C$ synthesize $P(\theta)$ with $\eps=0$, then $K\ket0\ket C=e^{2i\theta}\ket0\ket C$. For $\eps>0$, $M$ and $M^\dagger$ each contribute an error of at most $\eps$, so
\begin{equation}
\bigl\|K\ket0\ket C-e^{2i\theta}\ket0\ket C\bigr\|\le2\eps .
\end{equation}
As $K$ is unitary, it has an eigenvalue within $2\eps$ of $e^{2i\theta}$. The state $\ket1\ket C$ gives $e^{-2i\theta}$ in the same way, which proves Lemma~\ref{lem:spectrum}.

For Theorem~\ref{thm:lower} we count the possible eigenvalues of $K$. If $M$ has fewer than $t$ $T$ gates, we add $T$ gates on an idle qubit, which cancel in $K$. Let $X_dP_jX_d=\sigma_jP_j$ with $\sigma_j=\pm1$. Moving $X_d$ through $M^\dagger$ gives $K=C_0K'C_0^\dagger$ with
\begin{equation}
K'=i^\kappa R_1\cdots R_t\,R_t^{-\sigma_t}\cdots R_1^{-\sigma_1}P_{t+1},
\label{eq:word-K}
\end{equation}
where $i^\kappa P_{t+1}=X_dC_0^\dagger X_dC_0$ is a Pauli operator $P_{t+1}$ up to a phase, $\kappa\in\{0,1,2,3\}$. Hence $K$ and $K'$ have the same spectrum. Let $P_iP_j=(-1)^{\Lambda_{ij}}P_jP_i$, where the symmetric binary matrix $\Lambda$ has $t(t+1)/2$ free entries.

Suppose first that $P_1,\dots,P_{t+1}$ are independent, i.e., no product of different $P_j$ is proportional to the identity. The Paulis $\widehat P_j=X_j\prod_{i<j}Z_i^{\Lambda_{ij}}$ on $t+1$ qubits are also independent and have the same commutation relations. A Clifford gate therefore maps every $P_j$ to $\widehat P_j$, if necessary after adding idle qubits. It maps $K'$ to a word $\widehat K$ that acts on only $t+1$ qubits and depends only on $(\sigma,\kappa,\Lambda)$. Thus $K'$ has at most $2^{t+1}$ distinct eigenvalues, regardless of the size of the catalyst. If the $P_j$ are not independent, we add $t+1$ qubits and replace $P_j$ by $P_j\otimes Z_j$, where $Z_j$ acts on the $j$-th added qubit. These operators are independent with the same $(\sigma,\kappa,\Lambda)$, and the enlarged word acts as $K'$ when the added qubits are in $\ket0$. The eigenvalues of $K'$ are thus again among those of $\widehat K$.

Counting the choices of $\sigma$, $\kappa$ and $\Lambda$ gives at most
\begin{equation}
N_t=\underbrace{2^{t}}_{\sigma}\cdot\underbrace{4}_{\kappa}\cdot\underbrace{2^{t(t+1)/2}}_{\Lambda}\cdot\underbrace{2^{t+1}}_{\text{eigenvalues}}=2^{t^2/2+5t/2+3}
\label{eq:count}
\end{equation}
eigenvalues, which proves the first part of Theorem~\ref{thm:lower}. Each of them is within $2\eps$ of $e^{2i\theta}$ for at most a fraction $(2/\pi)\arcsin\eps\le\eps$ of all angles $\theta$. If every angle is synthesized, then $\eps N_t\ge1$ by Lemma~\ref{lem:spectrum}, i.e., $\lb\le t^2/2+5t/2+3$, and hence
\begin{equation}
t\ge\tfrac12\bigl(-5+\sqrt{1+8\lb}\bigr)>\sqrt{2\lb}-\tfrac52 ,
\label{eq:lower}
\end{equation}
which proves the bound on $\Tcat$.

\begin{figure}[htbp]
\includegraphics[width=\columnwidth]{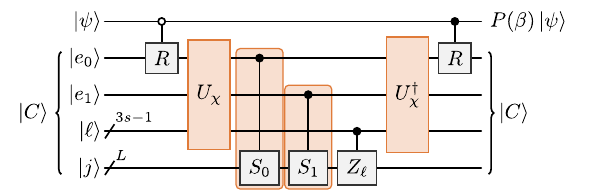}
\caption{The circuit $M$ of the tight-binding chain in the one-hot encoding. Only the orange gates contain $T$ gates. The output is given up to a Pauli $Z$ and the error $\eps$.}
\label{fig:circuit-m}
\end{figure}

\smallskip
\pdfbookmark[2]{The T-count of the tight-binding chain}{methods.chain}
\emph{The T-count of the tight-binding chain.---}
The circuit $M$ of the tight-binding chain can be decomposed as
\begin{align}
M=\begin{pmatrix}SR&0\\0&RS\end{pmatrix}
=\begin{pmatrix}I&0\\0&R\end{pmatrix}
\begin{pmatrix}S&0\\0&S\end{pmatrix}
\begin{pmatrix}R&0\\0&I\end{pmatrix}.
\end{align}
In the one-hot encoding (SM~\cite{SM}), the catalyst consists of $3s+1$ ancilla qubits and $L$ site qubits, and exactly one qubit of each group is in $\ket1$. The gate $R$ is then a Pauli-$Z$ gate on the ancilla qubit $e_0$ up to a sign, so $\mathrm{diag}(I,R)$ and $\mathrm{diag}(R,I)$ cost no $T$ gates. For $S$, we write the Hamiltonian as
\begin{align}
H=2^{-s}(S_0+S_1)+\sum_{\ell}w_\ell Z_\ell .
\label{eq:chain-terms}
\end{align}
Here $S_0$ and $S_1$ swap the sites of the even and the odd bonds, each $Z_\ell$ is diagonal with entries $\pm1$, and the $3s-1$ weights $w_\ell$ are powers of two. Each term belongs to one ancilla qubit, labeled $e_0$, $e_1$ and $\ell$ in Fig.~\ref{fig:circuit-m}. The gate $U_\chi$ distributes the excitation on $e_0$ over these qubits with the weights as probabilities. Each ancilla qubit then controls its term, and $U_\chi^\dagger$ undoes the first step.

Halving a probability takes two $T$ gates, and $U_\chi$ does this $3s$ times. The controlled $S_0$ and $S_1$ consist of $L-1$ controlled swaps with four $T$ gates each, and the controlled $Z_\ell$ are Clifford gates. In total, $M$ takes at most $2\cdot6s+4(L-1)$ $T$ gates, which is Eq.~\eqref{eq:perimeter}.

\smallskip
\pdfbookmark[2]{Three tasks}{methods.tasks}
\emph{Three tasks.---}Figure~\ref{fig:gains} compares the $T$-counts of three tasks. Every method is given the same total error, and the catalytic counts include the preparation of the catalysts. This preparation is cheap because the infidelity of a catalyst enters the total error once, however often the catalyst is used. The first task is $10^3$ rotations by one arbitrary angle with a total error of $3.6\times10^{-6}$. Each rotation takes eleven $T$ gates (Fig.~\ref{fig:tcount}), and the preparation adds at most $1.2$ per rotation. The second is the Ising model of the main text, $2.8\times10^5$ rotations with a total error of $10^{-3}$. Preparing its two catalysts adds $0.003$ $T$ gates per rotation. The third is qDRIFT for a Hamiltonian $\sum_jh_jP_j$ with $\lambda=\sum_j|h_j|$, evolution time $\mathcal T=100/\lambda$ and simulation error $\eps=0.02$. One catalyst serves all $10^6$ rotations, which have no synthesis error, and its preparation is negligible. For this task, the $T$-count per rotation is the total $T$-count divided by $2\lambda^2\mathcal T^2/\eps=10^6$, the number of rotations that qDRIFT needs for this error. With the preparation included, catalytic circuits need between a third and two thirds of the $T$ gates of mixed fallback synthesis. The preparation is repaid after at most about 150 rotations (S2, SM~\cite{SM}).

\end{document}

\setcounter{secnumdepth}{3}
\renewcommand{\theequation}{S\arabic{equation}}
\renewcommand{\thefigure}{S\arabic{figure}}
\renewcommand{\thetable}{S\arabic{table}}
\renewcommand{\thesection}{S\arabic{section}}
\renewcommand{\thesubsection}{\thesection.\arabic{subsection}}
\renewcommand{\thesubsubsection}{\thesubsection.\arabic{subsubsection}}
\makeatletter
\renewcommand{\p@subsection}{}
\renewcommand{\p@subsubsection}{}
\makeatother

\begin{center}
{\large\bfseries Supplemental Material for\\[3pt]
``Theta-cache: Breaking the logarithmic $T$-count barrier with reusable catalysts''}
\end{center}
\vspace{0.5em}

Section~\ref{sm:level} defines catalytic synthesis next to synthesis without a catalyst, and the offline and online cost of the cache. It shows that an imperfect catalyst adds its infidelity to the total error only once (Theorem~2 of the Letter), and that the online cost of every cache obeys the lower bound of Theorem~1. Section~\ref{sm:pauli} builds caches for practical accuracies from palindrome words, verifies Eq.~(\LetterUpperEquation) of the Letter by computer, bounds their offline cost, and applies them to quantum simulation (Sec.~\ref{sm:app}). Section~\ref{sm:design} builds a cache for every angle and every accuracy with an online cost of $O(\sqrt{\lb})$ and an offline cost of $O(\log(1/\delta))$, which proves Theorem~3 of the Letter.
\begingroup
\makeatletter
\renewcommand{\toc@@font}{\fontsize{9}{10}\selectfont}
\renewcommand{\l@f@section}{\addvspace{2pt}\bfseries}
\makeatother
\tableofcontents
\endgroup

\section{Synthesis from scratch and with a \texorpdfstring{$\theta$}{theta}-cache}\label{sm:level}
A fundamental problem in logical compilation
is to approximate an arbitrary single-qubit phase gate
\begin{align}
P(\theta)=
\begin{pmatrix}
    e^{i\theta}&0\\
    0&e^{-i\theta}
\end{pmatrix}
=e^{i\theta Z}
\end{align}
to a prescribed accuracy $\varepsilon$ using Clifford
and $T$ gates.
The importance of this problem extends to arbitrary
multi-qubit Pauli rotations.
In particular, for any non-identity Pauli string
$Q\in\{I,X,Y,Z\}^{\otimes n}$, there exists a Clifford
unitary $C$ such that $Q=C^\dagger Z_1 C$.
Consequently, $e^{i\theta Q} =C^\dagger e^{i\theta Z_1}C$. 

Throughout this Supplemental Material (SM),
the $T$ gate is the Pauli rotation $T = e^{i\alpha}e^{-i\alpha Z}$ with the angle $\alpha = \pi/8$.
Any Clifford gate is a product of rotations $e^{\pm i({\pi}/{4}) P}$ about Pauli operators $P \in \{I,X,Y,Z\}^{\otimes n}$, up to a global phase.
We use the operator norm $\|U\| = \max_{\|\psi\|=1}\left\| U \ket{\psi}\right\|_2$ to measure the distance between two unitaries.
For vectors, $\|\cdot\|$ denotes the Euclidean norm $\|\cdot\|_2$.
The number of bits of precision is $\lb$.
In this section, we ask how the minimum number of $T$ gates scales with $\lb$ to reach the desired accuracy of the phase gate $P(\theta)$.

\subsection{Ancilla-free synthesis}
The \textit{ancilla-free synthesis} asks for circuits $M=e^{i\varphi}B_0TB_1T\cdots TB_t$ such that $\|M-P(\theta)\|\leq\varepsilon$.
Here $B_j\in\mathrm{Cliff}(1)=\langle H,S\rangle$ are the single-qubit Clifford gates.
The number $t$ of $T$ gates in $M$ is called the $T$-count of $M$.
Suppose that circuits with a limited number of $T$ gates, which differ in their Clifford gates, approximate every rotation angle up to an additive error $\varepsilon$.
Then about $1/\varepsilon$ different circuits are needed to cover all angles.
By counting the available circuits, we can show a fundamental lower bound on the $T$-count in $M$ to reach the desired accuracy.

\begin{lemma}[{Number of ancilla-free circuits~\cite[Lemma~2]{yang_2026_memory}}]\label{lemma:ancilla-free-count}
    Up to a global phase, there are $N_t = 72\cdot2^t-48$ distinct circuits $M=e^{i\varphi}B_0TB_1T\cdots TB_t$ with at most $t$ $T$ gates.
\end{lemma}
\begin{proof}
    We move all Clifford gates to the front. Conjugation by a Clifford gate maps the Pauli operator $Z$ in $T=e^{i\alpha}e^{-i\alpha Z}$ to another signed Pauli operator. Up to the phase $\varphi$, we thus have
    \begin{align}
        M&=e^{i\varphi}B_0TB_1T\cdots TB_t
        =e^{i\varphi}\left(B_0\cdots B_t\right)\prod_{j=1}^{t}\left(B_j\cdots B_t\right)^\dagger T\left(B_j\cdots B_t\right)\notag\\
        &=e^{i\varphi}C_0\prod_{j=1}^{t}R_j,\qquad R_j=e^{i\alpha P_j}, \label{eq:rotation-form}
    \end{align}
    where $C_0$ is a Clifford gate, the $P_j$ are signed Pauli operators, and products are ordered from left to right.

 If $P_j$ has a negative sign, we write $e^{-i\alpha P}=e^{-i(\pi/4)P}e^{i\alpha P}$, and if $P_j=P_{j+1}$, we write $R_jR_{j+1}=e^{i(\pi/4)P_j}$. In both cases, the Clifford gate $e^{\pm i(\pi/4)P}$ can be moved to the front and absorbed into $C_0$, which only changes the $P_i$ with $i<j$. Going through the rotations from right to left, we can thus assume that $k\leq t$ rotations are left, with $P_j\in\{X,Y,Z\}$ and $P_j\neq P_{j+1}$.
    There are $24$ single-qubit Clifford gates $C_0$ up to a phase. For $k\geq1$, there are $3$ choices for $P_1$ and $2$ choices for each of $P_2,\dots,P_k$. In total, these are
    \begin{align}
       N_t = 24+\sum_{k=1}^t3\cdot2^{k-1}\cdot24=72\cdot2^t-48
    \end{align}
    products, and each of them is a circuit with at most $t$ $T$ gates.

    Suppose that two different products agree up to a phase, i.e., $C_0R_1\cdots R_k=e^{i\varphi}C_0'R_1'\cdots R_l'$. We cancel equal rotations at the end of both sides. If no rotation is left, then $C_0=e^{i\varphi}C_0'$ and the two products are equal, a contradiction. Otherwise, we can assume that $P_k\neq P_l'$, or that one side has no rotation left. Then
    \begin{align}
        R_1'\cdots R_l'\,R_k^\dagger\cdots R_1^\dagger=e^{-i\varphi}C_0'^\dagger C_0, \label{eq:distinct-reduced}
    \end{align}
    where neighboring rotations on the left side still have different Pauli operators. We conjugate Pauli operators by both sides. The right side is a Clifford gate and maps every Pauli operator to a single one. For the left side, we use that
    \begin{align}
        e^{\pm i\alpha Z}Xe^{\mp i\alpha Z}=\frac{X\mp Y}{\sqrt2},\qquad
        e^{\pm i\alpha Z}Ye^{\mp i\alpha Z}=\frac{Y\pm X}{\sqrt2},\qquad
        e^{\pm i\alpha Z}Ze^{\mp i\alpha Z}=Z, \label{eq:pauli-conjugation}
    \end{align}
    and likewise for $X$ and $Y$. We start from a Pauli operator that differs from the axis of the first rotation. After $h\geq1$ rotations, it becomes $2^{-h/2}(aX+bY+cZ)$ with $a,b,c\in\mathbb Z[\sqrt2]$, where the coefficient of the last rotation axis is divisible by $\sqrt2$ and the other two are not. This holds for $h=1$. The next rotation is about a different axis. It multiplies the coefficient of this axis by $\sqrt2$, and replaces the other two by their sum and difference. Exactly one of these two was divisible by $\sqrt2$, so neither the sum nor the difference is. The left side thus maps this Pauli operator to a combination of at least two Pauli operators, a contradiction.
\end{proof}

\begin{lemma}[{Fraction of diagonal circuits~\cite[Theorem~3]{yang_2026_memory}}]\label{lemma:ancilla-free-angles}
    Given $M=e^{i\varphi}C_0\prod_{j=1}^{k}R_j$ in Eq.~\eqref{eq:rotation-form} with $k\leq t$ $T$ gates for $2\lb\leq t\leq 3\lb$, at most a fraction $2^{-2\lb+o(\lb)}$ of the circuits satisfies $\|M-P(\theta)\|\leq\varepsilon$ for some $\theta$.
\end{lemma}

By Lemmas~\ref{lemma:ancilla-free-count} and~\ref{lemma:ancilla-free-angles}, the diagonal $M$ give at most $2^{t-2\lb+o(\lb)}$ distinct spectra $\{e^{i\theta},e^{-i\theta}\}$. Since $\Omega(1/\eps)$ spectra are needed to reach every angle up to an error $\varepsilon$, a typical angle requires
\begin{align}
    t\geq3\lb-o(\lb).
\end{align}

\subsection{Catalytic synthesis and the \texorpdfstring{$\theta$}{theta}-cache}\label{sm:robust}
The \textit{catalytic synthesis} replaces the clean ancillary state $\ket{0}^{\otimes m}$ with a general state $\ket{C}$ with magic, and further requires that $\ket{C}$ is exactly returned by $M$, i.e., there is a unitary $\widetilde U$ that satisfies
\begin{align}\label{eq:catalysis-synthesis}
    \forall\ket{\psi}, \quad M(\ket{\psi}\otimes\ket C) = (\widetilde U\ket{\psi})\otimes\ket C,
\qquad \min_{\phi\in\mathbb R}\|\widetilde U - e^{i\phi}P(\theta)\| \leq\varepsilon.
\end{align}
The pair $(M,\ket C)$ is the $\theta$-cache of the Letter: $\ket C$ is prepared once, and every rotation through $\theta$ applies $M$, which borrows $\ket C$ and returns it intact. In practice $\ket C$ is prepared imperfectly and used many times. Lemma~\ref{lem:catalyst-robust} shows that its infidelity enters the total error only once.

\begin{figure}[htbp]
    \centering
    \includegraphics[width=\textwidth]{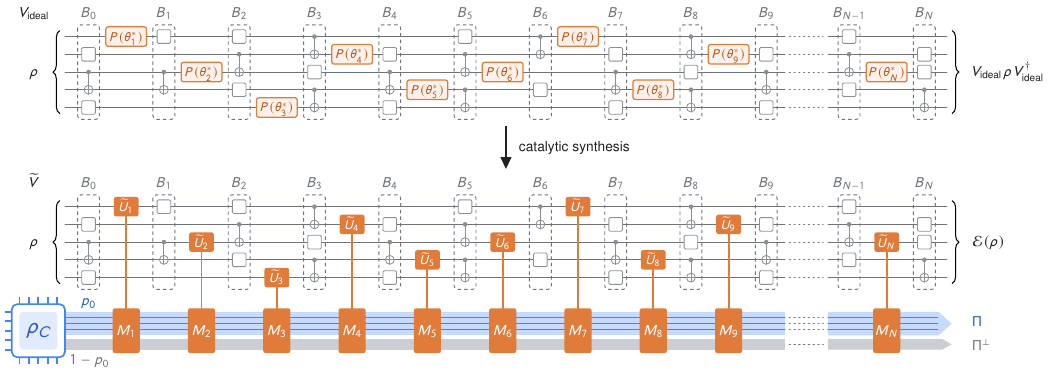}
    \caption{
    Ideal circuit $V_{\rm ideal}$ (top) and compiled circuit $\widetilde V$ (bottom) of Lemma~\ref{lem:catalyst-robust}. Dashed frames are the data unitaries $B_k$. The circuits $M_k$ act on the data and on the catalyst register. The bands are the parts of $\rho_C$ in $\ket C$ (blue) and orthogonal to $\ket C$ (gray).
    }
    \label{fig:noisy-catalyst}
\end{figure}

\begin{lemma}[Noisy catalyst, Theorem~2 of the Letter]
    \label{lem:catalyst-robust}\label{prop:robust}
    Let $V_{\rm ideal}=B_NP(\theta_N^*)\cdots B_1P(\theta_1^*)B_0$ with arbitrary data unitaries $B_k$.
    Let $M_k$ be a catalytic synthesis of $P(\theta_k^*)$ with accuracy $\varepsilon$, where all $M_k$ share the same catalyst $\ket C$.
    If the compiled circuit $\widetilde V=(B_N\otimes I)M_N\cdots (B_1\otimes I)M_1(B_0\otimes I)$
    acts on $\rho\otimes\rho_C$ and the catalyst register is then discarded, the realized channel $\mathcal E$ satisfies
    \begin{align}
        \frac12\left\|\mathcal E(\rho)-V_{\rm ideal}\,\rho\, V_{\rm ideal}^\dagger\right\|_1\leq N\varepsilon+(1-p_0),
        \qquad p_0=\bra C\rho_C\ket C,
    \end{align}
    where $\|\cdot\|_1$ is the trace norm.
\end{lemma}
\begin{proof}
    The circuits $V_{\rm ideal}$ and $\widetilde V$ are shown in Figure~\ref{fig:noisy-catalyst}.
    By definition, $M_k(\ket\psi\otimes\ket C)=(\widetilde U_k\ket\psi)\otimes\ket C$ with $\|\widetilde U_k-e^{i\phi_k}P(\theta_k^*)\|\leq\varepsilon$.
    Let $V_0=B_N\widetilde U_N\cdots B_1\widetilde U_1B_0$ and $\Pi=I\otimes\ket C\bra C$.
    The unitary $M_k$ maps the range of $\Pi$ onto itself, so it also preserves the orthogonal complement and $[M_k,\Pi]=0$.
    Data unitaries commute with $\Pi$ as well, so $[\widetilde V,\Pi]=0$.
    The parts of $\rho_C$ in $\ket C$ and orthogonal to $\ket C$, drawn as two bands in Figure~\ref{fig:noisy-catalyst}, therefore do not mix.

    Write $\Pi^\perp=I-\Pi$ and insert $I=\Pi+\Pi^\perp$ on both sides of $X=\widetilde V(\rho\otimes\rho_C)\widetilde V^\dagger$.
    The cross terms vanish after the partial trace, since $\operatorname{Tr}_C(\Pi X\Pi^\perp)=\operatorname{Tr}_C(X\Pi^\perp\Pi)=0$.
    The term $\Pi X\Pi=\widetilde V\Pi(\rho\otimes\rho_C)\Pi\widetilde V^\dagger$ gives $p_0V_0\rho V_0^\dagger$, and $\Pi^\perp X\Pi^\perp$ is positive with trace $1-p_0$.
    Therefore
    \begin{align}
        \mathcal E(\rho)=p_0\,V_0\rho V_0^\dagger+(1-p_0)\,\sigma_\rho
        \label{eq:noisy-catalyst-channel}
    \end{align}
    for some state $\sigma_\rho$, which is within trace distance $1-p_0$ of $V_0\rho V_0^\dagger$.
    The triangle inequality gives $\|V_0-e^{i\sum_k\phi_k}V_{\rm ideal}\|\leq N\varepsilon$, which bounds the trace distance between $V_0\rho V_0^\dagger$ and $V_{\rm ideal}\,\rho\, V_{\rm ideal}^\dagger$ by $N\varepsilon$.
\end{proof}

This bound in Lemma~\ref{lem:catalyst-robust} holds for every input state $\rho$, including states that are entangled with a reference system, since the data register and the $B_k$ are arbitrary. It is thus a bound on the diamond distance between $\mathcal E$ and the ideal channel $V_{\rm ideal}(\cdot) V_{\rm ideal}^\dagger$.

For a $\theta$-cache $(M,\ket C)$ that synthesizes $P(\theta)$ as in
Eq.~\eqref{eq:catalysis-synthesis}, we distinguish two contributions
to the $T$-count.
The \emph{online cost} $T_{\mathrm{online}}$ is the $T$-count $t$ of $M$, i.e., of
applying $M$ once to the data and catalyst registers.
We denote by
\begin{align}
    \Tcat(\eps)=\max_{\theta}\,\min_{(M,\ket C)}\,T_{\mathrm{online}}
    \label{eq:tcat}
\end{align}
the online cost of the best catalytic circuit for the worst angle,
where the minimum is over all unitary Clifford+$T$ circuits $M$ and
all catalysts $\ket C$ that satisfy Eq.~\eqref{eq:catalysis-synthesis}
with accuracy $\eps$.
The \emph{offline cost} $T_{\mathrm{offline}}(\delta)$ is the
$T$-count of preparing one catalyst state $\rho_C$ with infidelity
$1-\bra C\rho_C\ket C\leq\delta$.
This preparation may depend on $\theta$ and $\varepsilon$, but it
can be completed before the input state is available.
By Lemma~\ref{lem:catalyst-robust}, a single preparation suffices
for $N$ applications of $M$ with output trace distance at most
$N\varepsilon+\delta$.
With a shared catalyst, the amortized $T$-count per rotation is
$T_{\mathrm{online}}+T_{\mathrm{offline}}(\delta)/N$.
For $N\to\infty$, only the online cost $T_{\mathrm{online}}$ remains.

\subsection{Lower bound on the online cost}\label{sm:lower}
We now bound the online cost of every $\theta$-cache from below. The bound holds for catalysts of any size and for any offline cost, since it only uses Eq.~\eqref{eq:catalysis-synthesis}.

Let $X_d$ be the Pauli operator $X$ on the data qubit.
If $\varepsilon=0$, then Eq.~\eqref{eq:catalysis-synthesis} ensures the identity
$M X_d M^\dagger X_d \ket{\psi}\ket{C} = \left(e^{2i\theta Z} \ket{\psi}\right)\ket{C}$.
This means that $e^{\pm 2i\theta}$ must lie in the spectrum of $K = M X_d M^\dagger X_d$. In the case $\varepsilon > 0$, we have the following lemma.

\begin{lemma}[Spectral condition for catalytic synthesis]
    \label{lem:catalysis-spectrum}
    Suppose that $M$ and $\ket C$ satisfy
    Eq.~\eqref{eq:catalysis-synthesis} for $P(\theta)$
    with accuracy $\varepsilon$, then for $K=M X_d M^\dagger X_d$,
    \begin{align}
        \max_{\sigma\in\{-1,1\}}
        \min_{\lambda\in\operatorname{spec}(K)}
        \left|e^{2i\sigma\theta}-\lambda\right|
        \leq 2\varepsilon.
    \end{align}
\end{lemma}
\begin{proof}
    Write $\ket{b,C}=\ket{b}\otimes\ket{C}$ for $b\in\{0,1\}$, and let $\phi$ attain the minimum in Eq.~\eqref{eq:catalysis-synthesis}.
    Since $M\ket{b,C}=(\widetilde U\ket{b})\otimes\ket{C}$, $P(\theta)\ket{0}=e^{i\theta}\ket{0}$ and $P(\theta)\ket{1}=e^{-i\theta}\ket{1}$, the bound $\|(\widetilde U-e^{i\phi}P(\theta))\ket{b}\|\leq\varepsilon$ reads
\begin{align}\label{eq:catalysis-basis-bounds}
\left\|M\ket{0,C}-e^{i(\phi+\theta)}\ket{0,C}\right\|
\leq\varepsilon, \quad
\left\|M\ket{1,C}-e^{i(\phi-\theta)}\ket{1,C}\right\|
\leq\varepsilon.
\end{align}
Since $K\ket{0,C}=MX_dM^\dagger\ket{1,C}$, the triangle inequality then implies that
\begin{align}
\left\|K\ket{0,C}-e^{2i\theta}\ket{0,C}\right\|
&\leq \left\|MX_dM^\dagger\ket{1,C} - e^{-i(\phi-\theta)}M\ket{0,C}\right\|+
\left\|e^{-i(\phi-\theta)}M\ket{0,C}-e^{2i\theta}\ket{0,C}\right\|\\
&=\left\|M^\dagger\ket{1,C} - e^{-i(\phi-\theta)}(X_dM^\dagger) M\ket{0,C}\right\|+
\left\|e^{-i(\phi-\theta)}M\ket{0,C}-e^{2i\theta}\ket{0,C}\right\|\\
&=\left\|M^\dagger\ket{1,C} -e^{-i(\phi-\theta)}\ket{1,C}\right\|
+\left\|M\ket{0,C}-e^{i(\phi+\theta)}\ket{0,C}\right\|
\leq 2\varepsilon,
\end{align}
where in the second equality, we use the fact that $MX_d$ is unitary with inverse $X_dM^\dagger$ and the norm $\|\cdot\|$ is invariant under unitary transformations.
The last inequality uses this invariance once more: applying $M$ gives $\left\|M^\dagger\ket{1,C}-e^{-i(\phi-\theta)}\ket{1,C}\right\|=\left\|M\ket{1,C}-e^{i(\phi-\theta)}\ket{1,C}\right\|$, so both terms are bounded by Eq.~\eqref{eq:catalysis-basis-bounds}.
Similarly, we also have $\left\|K\ket{1,C}-e^{-2i\theta}\ket{1,C}\right\| \leq 2\varepsilon$.

It remains to turn these two approximate eigenvectors into a bound on the spectrum.
Since $K$ is unitary, it has an orthonormal eigenbasis $\{\ket{u_j}\}$ with $K\ket{u_j}=\lambda_j\ket{u_j}$.
For any unit vector $\ket{v}=\sum_j c_j\ket{u_j}$ and any $z\in\mathbb{C}$,
\begin{align}
\left\|(K-zI)\ket{v}\right\|^2
=\sum_j |c_j|^2\left|\lambda_j-z\right|^2
\geq \min_{\lambda\in\operatorname{spec}(K)}\left|\lambda-z\right|^2,
\end{align}
where we use $\sum_j|c_j|^2=1$.
Taking $\ket{v}=\ket{0,C}$ with $z=e^{2i\theta}$, and $\ket{v}=\ket{1,C}$ with $z=e^{-2i\theta}$, shows that both $e^{2i\theta}$ and $e^{-2i\theta}$ are within distance $2\varepsilon$ of $\operatorname{spec}(K)$, which proves the lemma.
\end{proof}

Lemma~\ref{lem:catalysis-spectrum} shows that an angle admitting a catalytic synthesis cannot lie far from the spectrum of $K$.
However, if $M$ contains only $t$ $T$ gates, the spectrum of $K$ is strongly restricted, as shown in Lemma~\ref{lem:catalysis-count}.

\begin{lemma}[Spectrum of $K$ for catalytic synthesis]
\label{lem:catalysis-count}
Let $M = C_0 \prod_{j=1}^{t}R_j$ with $R_j=e^{i\alpha P_j}$ as in Eq.~\eqref{eq:rotation-form}, where $C_0$ is an $n$-qubit Clifford gate and the $P_j$ are signed $n$-qubit Pauli operators. Then the spectrum of $K = M X_d M^\dagger X_d$, for all possible $n$, $C_0$ and $P_j$, contains at most $2^{{t^2}/2+{5t}/2+3}$ distinct values.
\end{lemma}
\begin{proof}
Let $X_dP_jX_d=\sigma_jP_j$ with $\sigma_j=\pm1$, so that $X_dR_j^\dagger X_d=R_j^{-\sigma_j}$.
Moving $X_d$ through $M^\dagger=R_t^\dagger\cdots R_1^\dagger C_0^\dagger$ gives
    \begin{align}
        K&= M X_d M^\dagger X_d =  C_0 \left(\prod_{j=1}^{t}R_j\right) X_d \left(\prod_{j=1}^{t}R_j\right)^\dagger  C_0^{\dagger} X_d
        = C_0 \left(\prod_{j=1}^{t}R_j\right)  \left(\prod_{j=1}^{t}R_j^{\sigma_j}\right)^\dagger X_d C_0^{\dagger} X_d \\
        &:=C_0V\,X_dC_0^\dagger X_d=C_0\left(V\,X_dC_0^\dagger X_dC_0\right)C_0^\dagger,\qquad
        V=R_1\cdots R_t\,R_t^{-\sigma_t}\cdots R_1^{-\sigma_1}.
    \end{align}
    Since $C_0^\dagger X_dC_0$ is a Pauli operator, $X_d(C_0^\dagger X_dC_0)=i^\kappa P_{t+1}$ for a Hermitian Pauli $P_{t+1}$ and $\kappa\in\{0,1,2,3\}$. Hence $K$ has the same spectrum as
    \begin{align}\label{eq:pauli-word}
        K':=C_0^\dagger KC_0=i^\kappa V P_{t+1}=i^\kappa\left(\prod_{j=1}^{t}e^{i\alpha P_j}\right)\left(\prod_{j=t}^{1}e^{-i\alpha\sigma_jP_j}\right)P_{t+1}.
    \end{align}
The word contains $t+1$ Pauli operators $P_1,\dots,P_t$ and $P_{t+1}$, and acts on $n$ qubits and has $2^n$ eigenvalues. 
Surprisingly, the number of distinct eigenvalues does not grow with $n$.
Let $P_iP_j=(-1)^{\Lambda_{ij}}P_jP_i$ for $1\leq i,j\leq t+1$, where $\Lambda$ is a symmetric $(t+1)\times(t+1)$ matrix over $\mathbb F_2$ with zero diagonal. 
If $\{P_j\}_{j=1}^{t+1}$ are independent, then, after adding idle qubits if necessary so that $n\geq t+1$, there exists a Clifford conjugation that transforms the $P_j$ into the canonical Pauli operators
\begin{align}\label{eq:standard-paulis}
        \widehat P_j=X_j\prod_{i<j}Z_i^{\Lambda_{ij}},\qquad j=1,\ldots,t+1,
\end{align}
supported on the first $t+1$ qubits.
This holds because the $\widehat P_j$ are also independent and share the same commutation relations $\widehat P_i \widehat P_j=(-1)^{\Lambda_{ij}}\widehat P_j \widehat P_i$ as the $P_j$.
Conjugating Eq.~\eqref{eq:pauli-word} by this Clifford gate simply replaces each $P_j$ by $\widehat P_j$, and gives a word $\widehat K$ that is
supported on the first ${t+1}$ qubits and depends only on $(\sigma,\kappa,\Lambda)$, and not on $n$. 
Conjugation does not change the set of eigenvalues, so $K'$ has the same distinct eigenvalues as $\widehat K$, and at most $2^{t+1}$ of them.
Since there are $2^t$ choices of $\sigma$, $4$ of $\kappa$, and $2^{t(t+1)/2}$ of $\Lambda$, the number of distinct eigenvalues is at most
\begin{align}\label{eq:count}
        2^t\cdot4\cdot2^{t(t+1)/2}\cdot2^{t+1}=2^{t^2/2+5t/2+3}.
\end{align}
If the $P_j$ are not independent, we add $t+1$ qubits and replace each $P_j$ by $P_j\otimes Z_j$, where $Z_j$ acts on the $j$-th newly added qubit. 
This extension makes the $P_j$ independent with the same $(\sigma,\kappa,\Lambda)$, so the count in Eq.~\eqref{eq:count} holds for it.
Since each $Z_j$ has the eigenvalues $\pm1$, the enlarged word is a direct sum of blocks, one for each choice of these signs. In each block, it acts as $K'$ with $P_j$ replaced by $\pm P_j$. The block with all signs $+1$ is $K'$ itself, so the eigenvalues of $K'$ are among those of the enlarged word, and hence among those of $\widehat K$.
\end{proof}

By Lemmas~\ref{lem:catalysis-spectrum} and~\ref{lem:catalysis-count}, $e^{2i\theta}$ is within $2\varepsilon$ of one of $2^{t^2/2+5t/2+3}$ numbers on the unit circle. This holds for at most a fraction $\varepsilon\cdot2^{t^2/2+5t/2+3}$ of the angles $\theta$. A typical angle therefore requires
\begin{align}
    t\geq\sqrt{2\lb}-O(1)
\end{align}
for any catalyst $\ket C$.

\section{Practical \texorpdfstring{$\theta$}{theta}-caches from palindrome words}\label{sm:pauli}

To bring the online $T$-count down to the scale $\sqrt{\lb}$ of the lower bound in Sec.~\ref{sm:level}, we adapt the catalyst to the rotation angle that we want to synthesize. Each angle then has its own catalyst, which is the $\theta$-cache of the Letter.
A \textit{generalized phase kickback} is a block-diagonal unitary $M$ on $\ket{\psi}\otimes\ket{C}$ with
\begin{align}
M=
\begin{pmatrix}
U_0&0\\
0&U_1
\end{pmatrix}, \quad U_0\ket C=e^{i\phi_0}\ket C,\quad
U_1\ket C=e^{i\phi_1}\ket C.
\end{align}
Since $M\ket\psi\ket C=e^{i(\phi_0+\phi_1)/2}P\left((\phi_0-\phi_1)/2\right)\ket\psi\ket C$, this is also a catalytic synthesis. 
The next lemma shows that this form is exhaustive: every exact catalytic circuit can be rewritten as a generalized phase kickback with the same $T$-count.

\begin{lemma}[Reduction to generalized phase kickback]
\label{lem:kickback-reduction}
Suppose that a Clifford+$T$ circuit $M$ containing $t$ $T$ gates
catalytically implements $P(\theta)$ exactly with a catalyst state
$\ket{C}$.
Then there exists a generalized phase kickback circuit $\widetilde M$
that implements $P(\theta)$ with the same $T$-count,
using the extended catalyst state
$\ket{\widetilde C}=\ket{0}_a\ket{C}$.
\end{lemma}
\begin{proof}
By definition, we have
$M\ket{0}_d\ket C=e^{i(\phi+\theta)}\ket{0}_d\ket C$ and $M\ket{1}_d\ket C =e^{i(\phi-\theta)}\ket{1}_d\ket{C}$.
We then take $\ket{\widetilde C}=\ket0_a\ket C$ and 
\begin{align}
    \widetilde M=\mathrm{CNOT}_{d\to a}(I_2\otimes M_{aC})\mathrm{CNOT}_{d\to a} = \begin{pmatrix}
    M_{aC}&0\\
    0&X_a M_{aC} X_a
    \end{pmatrix}.
\end{align}

Since all three factors are block-diagonal with respect to the qubit $d$, so is $\widetilde M$. We further conclude that
$\widetilde M \ket{0}_d\ket{0}_a\ket C = e^{i(\phi+\theta)}\ket{0}_d\ket{0}_a \ket{C}$ and $\widetilde M \ket{1}_d\ket{0}_a\ket C = e^{i(\phi-\theta)}\ket{1}_d\ket{0}_a \ket{C}$, which proves the lemma.
\end{proof}

\subsection{Kickback with Pauli rotations}\label{sm:kick}
By Lemma~\ref{lem:kickback-reduction}, every exact catalytic synthesis can be turned into a generalized phase kickback with the same $T$-count.
It therefore suffices to design the two blocks of $M=\mathrm{diag}(U_0,U_1)$: they must share an eigenvector $\ket C$, and $M$ must contain few $T$ gates. We simplify this problem in three steps. We write both blocks as products of Pauli rotations, choose opposite rotation angles in the two blocks, and finally require $U_1=U_0^\dagger$. 

Consider the circuit $M_{aC}$ in the proof of Lemma~\ref{lem:kickback-reduction}, which has $t$ $T$ gates. As in Eq.~\eqref{eq:rotation-form}, it is a Clifford gate $C_0$ times $t$ rotations $e^{i\alpha P}$ about signed Pauli operators $P$. The Clifford gate $C_0$ is, up to a phase, a product of rotations $e^{i(\pi/4)P}$. Hence, up to a phase,
\begin{align}\label{eq:block-rotations}
    U_0=M_{aC}=\prod_{j=1}^m e^{i\gamma_jP_j},\qquad
    U_1=X_aM_{aC}X_a=\prod_{j=1}^m e^{i\sigma_j\gamma_jP_j},\qquad
    \gamma_j\in\left\{\alpha,\frac\pi4\right\},
\end{align}
where products are ordered from left to right, exactly $t$ of the angles $\gamma_j$ equal $\alpha=\pi/8$, and $\sigma_j=\pm1$ is defined by $X_aP_jX_a=\sigma_jP_j$. The two blocks contain the same rotations in the same order and differ only in the signs $\sigma_j$.
Since $M = \mathrm{diag}(U_0,U_1)$,
a sign $\sigma_j=1$ gives the factor $e^{i\gamma_jI_2\otimes P_j}$ of $\widetilde M$, which acts on the catalyst only. It sits between the other factors and does not commute with them in general, so it cannot be moved into the preparation of the catalyst. Lemma~\ref{lem:opposite-angles} below turns it into rotations of the other kind at no $T$ cost.
For $\sigma_j=-1$, the corresponding factor of $\widetilde M$ is $e^{i\gamma_jZ_d\otimes P_j}$, which acts on both the data and the catalyst.
Rotations of this form are also the building blocks of lattice surgery~\cite{Litinski2019}.
We therefore choose $\sigma_j=-1$ for all $j$, so that $U_1$ is $U_0$ with the opposite angles. The following lemma shows that this choice does not exclude any exact catalytic circuit.

\begin{lemma}[Opposite angles]\label{lem:opposite-angles}
    If a Clifford+$T$ circuit with $t$ $T$ gates catalytically implements $P(\theta)$ exactly, then so does a circuit with at most $t$ $T$ gates of the form
    \begin{align}
        M=\prod_{j=1}^me^{i\gamma_jZ_d\otimes Q_j}=\begin{pmatrix}W&0\\0&W'\end{pmatrix},\qquad
        W=\prod_{j=1}^me^{i\gamma_jQ_j},\qquad W'=\prod_{j=1}^me^{-i\gamma_jQ_j},
        \label{eq:smword}
    \end{align}
    where $\gamma_j\in\{\alpha,\pi/4\}$ and the $Q_j$ are signed Pauli operators on the catalyst register.
\end{lemma}
\begin{proof}
    We start from Eq.~\eqref{eq:block-rotations} and replace every factor with $\sigma_j=1$. If $P_j=\pm I$, the factor is a global phase and can be dropped. Otherwise, let $Q$ be a Pauli operator that anticommutes with $P_j$, and let $Q'=-iQP_j$. Then $Q'$ is a signed Pauli operator that anticommutes with $Q$, and $iQQ'=P_j$. Since $Z_d^2=I_2$,
    \begin{align}\label{eq:uncontrolled-rotation}
        e^{i\frac\pi4Z_d\otimes Q}\,e^{i\gamma_jZ_d\otimes Q'}\,e^{-i\frac\pi4Z_d\otimes Q}
        =e^{i\gamma_j\,I_2\otimes iQQ'}
        =e^{i\gamma_j\,I_2\otimes P_j}.
    \end{align}
    A rotation on the catalyst alone is thus a product of three rotations about operators $Z_d\otimes Q_j$, of which the two additional ones are Clifford gates. The unitary $\widetilde M$ does not change up to a phase, and neither does its catalyst.
\end{proof}

We call $W$ a \emph{word}. It determines the whole circuit, and its $T$-count is the number of angles $\gamma_j=\alpha$. 
It remains to find words for which $W$ and $W'$ share an eigenvector, i.e., a vector $\ket{C}$ such that
\begin{align}
       W \ket{C} = e^{i\phi_0} \ket{C}, \quad  W' \ket{C} = e^{i\phi_1} \ket{C},
\end{align}
where $(\phi_0 - \phi_1)/2$ is the target angle $\theta$ up to a multiple of $\pi/4$.
We reach this condition by setting $W'=W^\dagger$ with $M=\mathrm{diag}(W,W^\dagger)$ and $\phi_0 = -\phi_1 = \theta$.
The eigenvector of $W$ with eigenvalue $e^{i\theta}$ is then the catalyst, and the design reduces to the spectrum of a single word $W$.
The inverse $W^\dagger$ has the opposite angles and the reverse order of the rotations, while $W'$ only has the opposite angles.
We therefore choose $W$ as a \emph{palindrome word}:
\begin{align}
    W=A\,D\,\widetilde A, \quad\text{ where }  A=\prod_{j=1}^se^{i\alpha Q_j},\quad D=\Bigl(\prod_{i=1}^ae^{i\frac\pi4P_i}\Bigr)\bigl(e^{i\alpha P'}\bigr)^c,\quad \widetilde A=\prod_{j=s}^1e^{i\alpha Q_j}.
\label{eq:centred}
\end{align}
Here  $\widetilde A$ is $A$ in reverse order and $\alpha = \pi /8$. 
We also require $[P_j,P'] = [P_j,P_k] = 0$ for $j \neq k$.
We call $D$ the \emph{centre word} of $W$. It contains mutually commuting $\pi/4$ Pauli rotations and, for $c=1$, a single $\pi/8$ Pauli rotation.
The whole word contains $t=2s+c$ $T$ gates with $c\in\{0,1\}$.
By the argument in the proof of Lemma~\ref{lem:catalysis-count}, the eigenphases of $W$ over all Pauli realizations are determined by the commutation matrix
\begin{align}
\Omega=\begin{pmatrix}\Lambda&B&y\\B^{\mathsf T}&0&0\\y^{\mathsf T}&0&0\end{pmatrix},\qquad
Q_iQ_j=(-1)^{\Lambda_{ij}}Q_jQ_i,\quad Q_jP_i=(-1)^{B_{ji}}P_iQ_j,\quad Q_jP'=(-1)^{y_j}P'Q_j ,
\end{align}
where the last row and column are absent for $c=0$.

If $\ket C$ is an eigenvector of $W$ with eigenvalue $e^{i \phi}$, the circuit of Eq.~\eqref{eq:smword} implements $e^{i\phi Z_d}$.
With the Clifford gates $e^{ik(\pi/4)Z}$ and conjugation by Pauli gates, this gives all angles $\theta = \pm\phi+k\pi/4$ with the same catalyst. Hence only the \emph{folded} phase matters:
\begin{align}
f(\phi)=\min\Bigl(\phi\bmod\frac\pi4,\ \frac\pi4-\phi\bmod\frac\pi4\Bigr)\in[0,\alpha]
\label{eq:fold}
\end{align}
For given $(\Lambda, B,y)$, we can always choose the $s$-qubit Pauli operators
\begin{align}
Q_j=X_j\prod_{i<j}Z_i^{\Lambda_{ij}},\quad P_i=\pm\prod_jZ_j^{B_{ji}},\quad P'=\pm\prod_jZ_j^{y_j},
\label{eq:realization}
\end{align}
where $X_j,Z_j$ for $j = 1,\cdots,s$ are the Pauli operators $X$ and $Z$ on the $j$-th catalyst qubit.
By the argument in the proof of Lemma~\ref{lem:catalysis-count}, every eigenvalue of a palindrome word with the same $(\Lambda,B,y)$ is an eigenvalue of this form for some choice of the signs. 

\subsection{Enumeration of palindrome words}
We now define the set of angles that we compute with $t=2s+c$ $T$ gates.
The Clifford gate $\prod_ie^{i(\pi/4)P_i}$ in $D$ depends on $B$ only through $\Gamma=BB^{\mathsf T}$ modulo 2, up to a global phase and a product of the $Z_j$.
The entry $\Gamma_{jk}$ is the parity of the number of $P_i$ that anticommute with both $Q_j$ and $Q_k$.
For each symmetric binary matrix $\Gamma$, we therefore fix one matrix $B$ with $BB^{\mathsf T}=\Gamma$ and at most $s+1$ columns~\cite{Lempel1975}.
This leaves $2^{\lfloor t^2/4\rfloor}$ cases $(\Lambda,\Gamma,y)$.
For each case and each choice of the signs in Eq.~\eqref{eq:realization}, we construct $W$ from Eq.~\eqref{eq:centred} and diagonalize it. The folded eigenphases form the finite set
\begin{align}
\Phi_t=\bigl\{f(\phi):\ e^{i\phi}\text{ is an eigenvalue of one of these }W\bigr\}\subset[0,\alpha].
\label{eq:angle-set}
\end{align}
We add the angles $0$ of the identity and $\alpha$ of a single $T$ gate, and order the elements of $\Phi_t\cup\{0,\alpha\}$ as $0=\varphi_0<\varphi_1<\dots<\varphi_K=\alpha$.
For a target angle $\theta$, we choose the $\varphi_k$ closest to $f(\theta)$, and the corresponding eigenvector of $W$ is the catalyst.
The error is largest when $f(\theta)$ lies in the middle of the widest gap, so the error for the worst target is
\begin{align}
r_t:=\max_{\theta\in\mathbb R}\,\min_{0\le k\le K}|f(\theta)-\varphi_k|=\frac12\max_{0\le k<K}(\varphi_{k+1}-\varphi_k).
\label{eq:rt}
\end{align}

\begin{figure}[htbp]
    \centering
    \begin{minipage}[c]{0.38\textwidth}
        \centering
        \includegraphics[width=\linewidth]{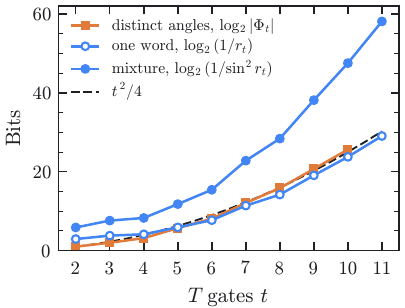}
    \end{minipage}\hspace{0.03\textwidth}
    \begin{minipage}[c]{0.52\textwidth}
        \footnotesize
        \begin{ruledtabular}
        \begin{tabular}{rrccD{.}{.}{2.1}}
$t$ & $|\Phi_t|$ & $r_t\le$ & Mixture $\le$ & \multicolumn{1}{c}{$T$ gates of Ref.~\cite{Motlagh2026}}\\
\colrule
2 & 2 & $1.31\times10^{-1}$ & $1.71\times10^{-2}$ & \multicolumn{1}{c}{---}\\
3 & 4 & $7.16\times10^{-2}$ & $5.12\times10^{-3}$ & \multicolumn{1}{c}{---}\\
4 & 9 & $5.68\times10^{-2}$ & $3.22\times10^{-3}$ & \multicolumn{1}{c}{---}\\
5 & 52 & $1.68\times10^{-2}$ & $2.81\times10^{-4}$ & \multicolumn{1}{c}{---}\\
6 & 275 & $4.76\times10^{-3}$ & $2.27\times10^{-5}$ & 4.5\\
7 & 4\,354 & $3.69\times10^{-4}$ & $1.36\times10^{-7}$ & 6.6\\
8 & 59\,661 & $5.31\times10^{-5}$ & $2.82\times10^{-9}$ & 8.2\\
9 & 1\,716\,948 & $1.81\times10^{-6}$ & $3.26\times10^{-12}$ & 11.1\\
10 & 52\,478\,619 & $6.96\times10^{-8}$ & $4.84\times10^{-15}$ & 13.8\\
11 & --- & $1.79\times10^{-9}$ & $3.18\times10^{-18}$ & 16.8
\end{tabular}
        \end{ruledtabular}
    \end{minipage}
    \caption{Palindrome words with $t$ $T$ gates. Left: number $|\Phi_t|$ of distinct folded angles, and accuracy reached for every target by one word (open) and by a mixture of two words (filled), all in bits. Dashed: $t^2/4$. Right: the same data, with upper bounds rounded up. Last column: mean number of $T$ gates of Ref.~\cite{Motlagh2026} at the accuracy of the mixture.}
    \label{fig:words}
\end{figure}

Figure~\ref{fig:words} shows how closely these words approach a target angle. The number of distinct angles, counted in double precision, stays within a factor of two of the number $2^{\lfloor t^2/4\rfloor}$ of cases, and the number of accurate bits grows at the same rate. 
The table in Fig.~\ref{fig:words} lists upper bounds on $r_t$ for $2\le t\le11$, which are verified in integer arithmetic as described below.
Let $r_t\le\eps<r_{t-1}$ with $2\le t\le11$, where $r_1=\alpha/2$ since one $T$ gate gives the angles $0$ and $\alpha$. Since $r_t\le\eps$, $t$ $T$ gates suffice for every target, i.e., $\Tcat(\eps)\le t$.
The values in the table satisfy $t<2\sqrt{\log_2(1/r_{t-1})}+3/2$, and $\eps<r_{t-1}$ gives $\log_2(1/r_{t-1})<\lb$.
For $\eps\ge r_1$, one $T$ gate suffices and the bound is trivial.
Hence
\begin{align}
\Tcat(\eps)<2\sqrt{\lb}+\frac32\qquad\text{for all }\eps\ge1.79\times10^{-9},
\end{align}
with catalysts of $\lfloor t/2\rfloor\le5$ qubits. This is Eq.~(\LetterUpperEquation) of the Letter.

\emph{Verification in integer arithmetic.} Floating-point numbers only propose the words and their eigenvalues, and the check itself uses integers. Each word has the form $W=N/2^e$, where $N$ is a matrix over $\mathbb Z[e^{i\pi/8}]$ that is computed exactly. Since $W$ is unitary, for every vector $z\neq0$ and every number $\mu$ it has an eigenvalue within the distance $\rho=\|Wz-\mu z\|/\|z\|$ of $\mu$. We round a floating-point eigenpair to rational $z$ and $\mu$, and bound $\rho$ from above with integers.

After folding, this gives an ordered list of numbers $\mu_i$ from $1$ to $e^{i\pi/8}$, each within $\rho_i$ of an exact eigenvalue. Neighboring exact eigenvalues are at most $c_i=|\mu_i-\mu_{i+1}|+\rho_i+\rho_{i+1}$ apart, so their angles differ by at most $c_i(1+c_i^2/20)$. These differences sum to less than $0.4$, so the list covers $[0,\pi/8]$ without winding around the circle. Every target is thus within $\max_ic_i(1+c_i^2/20)/2$ of an exact angle, which is the bound on $r_t$ in Fig.~\ref{fig:words}. The list has 3\,109\,234 elements for $t=10$ and 128\,044\,073 for $t=11$.

 A random choice between two words doubles the number of accurate bits at the same number of $T$ gates, since their errors cancel to first order~\cite{Campbell2017,Hastings2017}. Let $\varphi_k<f(\theta)<\varphi_{k+1}$ be the two angles next to the target, with the errors $d_1=\varphi_k-f(\theta)$ and $d_2=\varphi_{k+1}-f(\theta)$. We apply the first rotation with probability $p=\sin2d_2/(\sin2d_2-\sin2d_1)$ and the second one otherwise. The coherence of the data qubit is then multiplied by $\mu=pe^{2id_1}+(1-p)e^{2id_2}$ relative to the target. This number is real, and the diamond distance to the target is
\begin{align}
\frac{1-\mu}2=\frac12\left(1-\frac{\cos(d_2-d_1)}{\cos(d_1+d_2)}\right)\le\sin^2\frac{\varphi_{k+1}-\varphi_k}2\le\sin^2r_t .
\label{eq:mixture}
\end{align}
The table in Fig.~\ref{fig:words} lists this bound. Its last column is the mean cost $0.290\log_2(1/\epsilon)+0.28$ of Ref.~\cite{Motlagh2026}, where $\epsilon$ is twice our diamond distance. This fit was obtained for $\epsilon\ge10^{-12}$ and is extrapolated for $t\ge10$. From $t=8$ on, the mixture needs fewer $T$ gates. It takes two catalysts for each angle, whereas Ref.~\cite{Motlagh2026} uses three catalyst qubits for all angles, together with measurements and feedforward. A mixture is not a unitary circuit, so $\Tcat$ and Theorem~1 of the Letter do not refer to it.

\subsection{Quantum simulation with a \texorpdfstring{$\theta$}{theta}-cache}\label{sm:app}

\begin{table}[htbp]
\caption{$T$ gates per rotation at equal total error (Fig.~\LetterGainsFigure{} of the Letter). For qDRIFT, the total number of $T$ gates is divided by $2\lambda^2\mathcal T^2/\eps$, the number of rotations at the largest step $\tau_0$ (Sec.~\ref{sm:qdrift}). For the Ising model, the error is relative to the Trotter circuit. Last column: number of catalytic rotations whose savings over mixed fallback synthesis repay the preparation.}\label{tab:gains}
\begin{ruledtabular}
\begin{tabular}{lcccccD{.}{.}{2.1}D{.}{.}{1.4}D{.}{.}{3.0}}
 & & & & \multicolumn{2}{c}{Without a catalyst} & \multicolumn{2}{c}{$\theta$-cache} & \\
\cmidrule(lr){5-6}\cmidrule(lr){7-8}
Task & Catalysts & Rotations $N$ & Total error & Ancilla-free & Mixed fallback & \multicolumn{1}{c}{Online} & \multicolumn{1}{c}{Offline} & \multicolumn{1}{c}{Repaid after}\\
\colrule
One arbitrary angle & 1 & $10^{3}$ & $3.6\times10^{-6}$ & 86.5 & 19.7 & 11 & 1.2 & 150\\
Ising model & 2 & $2.8\times10^{5}$ & $10^{-3}$ & 83.4 & 19.7 & 10 & 0.003 & 94\\
qDRIFT & 1 & $1.0\times10^{6}$ & $0.02$ & 97.1 & 21.8 & 8.1 & 0.0001 & 10
\end{tabular}
\end{ruledtabular}
\end{table}

In the $\theta$-cache of the Letter, a catalyst is prepared once for one angle and borrowed by every rotation through this angle. This pays off when one known angle is used many times. We first determine how many times are enough (Sec.~\ref{sm:pays-off}). We then treat two simulations that contain only a few distinct angles: the Trotterized Ising model, which needs two catalysts (Sec.~\ref{sm:tfim}), and randomized product formulas, where one catalyst serves every Hamiltonian (Sec.~\ref{sm:qdrift}). The paragraph \emph{Three tasks} in the Methods of the Letter is a condensed version of this subsection. Table~\ref{tab:gains} lists the numbers of Fig.~\LetterGainsFigure{} there.

\subsubsection{When the \texorpdfstring{$\theta$}{theta}-cache pays off}\label{sm:pays-off}

Let $W$ be a palindrome word with $W\ket C=e^{i\phi}\ket C$. We replace the operator $Z_d$ in Eq.~\eqref{eq:smword} by a Pauli string $P$ on any number of data qubits. The circuit then applies $W$ to the catalyst if the data are in an eigenstate of $P$ with eigenvalue $1$, and $W^\dagger$ if the eigenvalue is $-1$. Hence
\begin{align}\label{eq:cache-rotation}
    \Bigl(\prod_{j=1}^me^{i\gamma_jP\otimes Q_j}\Bigr)\bigl(\ket\psi\otimes\ket C\bigr)=\bigl(e^{i\phi P}\ket\psi\bigr)\otimes\ket C .
\end{align}
The catalyst depends on the angle but not on $P$, and $-P$ gives the opposite angle. A first-order Trotter circuit for $H=\sum_jh_jP_j$ with a fixed time step therefore needs only one catalyst for each distinct magnitude $|h_j|$.

 Let $W=AD\widetilde A$ be a word with $t=2s+c$ $T$ gates in the realization of Eq.~\eqref{eq:realization}. There, all $Q_j$ are real symmetric matrices and $D$ is diagonal, so $D^{1/2}\widetilde A\,A\,D^{1/2}$ is a symmetric unitary matrix. Its eigenvectors $\ket r$ can be chosen real, and each of them gives a catalyst $\ket C=AD^{1/2}\ket r$. We prepare $\ket r$ qubit by qubit with at most $2^s-1$ rotations. For $c=1$, $D^{1/2}$ contains one more rotation, by the angle $\pi/16$. All other factors of $AD^{1/2}$ are rotations by $\pi/8$: $s$ in $A$ and at most $s+1$ in $D^{1/2}$, since the enumeration uses centre words with at most $s+1$ Clifford factors. They take at most $t+1$ $T$ gates. If each of the $n$ rotations is synthesized without a catalyst to an error of $\sqrt\delta/n$, the infidelity is at most $\delta$, and
\begin{align}\label{eq:word-offline}
    T_{\mathrm{offline}}(\delta)\leq n\,T_{\mathrm{rot}}\bigl(\sqrt\delta/n\bigr)+t+1,\qquad n=2^s-1+c .
\end{align}
Here $T_{\mathrm{rot}}(\epsilon)$ is the $T$-count of one such rotation with error $\epsilon$. We estimate it by the mean $3.02\log_2(1/\epsilon)+1.77$ of ancilla-free synthesis~\cite{Kliuchnikov2023}. A word with ten $T$ gates needs at most $n=31$ rotations, which gives $T_{\mathrm{offline}}=1.2\times10^3$ at $\delta=10^{-4}$.

By Lemma~\ref{lem:catalyst-robust}, $N$ rotations of accuracy $\eps$ and a catalyst of infidelity $\delta$ lead to a total error of at most $N\eps+\delta$. On average, each rotation costs $T_{\mathrm{online}}+T_{\mathrm{offline}}(\delta)/N$. A method without a catalyst that takes $T_0>T_{\mathrm{online}}$ $T$ gates per rotation at the same accuracy $\eps$ is more expensive as soon as
\begin{align}\label{eq:break-even}
    N>\frac{T_{\mathrm{offline}}(\delta)}{T_0-T_{\mathrm{online}}} .
\end{align}
We compare with mixed fallback synthesis, the best published method without catalysts, where $T_0=0.53\lb+4.86$~\cite{Kliuchnikov2023}. At $\eps=\certRadius$, ten $T$ gates suffice for every angle, whereas $T_0=17.5$. With $\delta=10^{-4}$, fewer than $160$ rotations repay the preparation.

As an example, consider $10^3$ rotations through one arbitrary angle with a total error of $3.6\times10^{-6}$. Eleven $T$ gates reach every angle to within $1.79\times10^{-9}$ (Fig.~\ref{fig:words}), so the angle errors use half of the total error. The other half is left for the infidelity $\delta=1.8\times10^{-6}$ of the catalyst. Its preparation, synthesized with gridsynth~\cite{RossSelinger2016,pygridsynth}, takes at most $1.2\times10^3$ $T$ gates for $100$ random words. Each rotation thus costs at most $11+1.2=12.2$ $T$ gates. Without a catalyst, each rotation can have an error of $3.6\times10^{-9}$, which takes $19.7$ $T$ gates with mixed fallback synthesis and $86.5$ with ancilla-free synthesis. If the total error is proportional to the number of rotations, about $150$ of them repay the preparation.

\subsubsection{Trotterized Ising model: two catalysts}\label{sm:tfim}
We consider the two-dimensional Ising model in a transverse field, $H=-J\sum_{\langle ij\rangle}Z_iZ_j-h\sum_iX_i$, on a $10\times10$ square lattice with open boundaries. The field $h/J=3.04438$ is the critical field of the infinite lattice~\cite{BloteDeng2002}. A Trotter circuit with $R$ steps of length $\Delta t$ is
\begin{align}
U_R=\Bigl[\prod_ie^{ia_hX_i}\ \prod_{\langle ij\rangle}e^{ia_JZ_iZ_j}\Bigr]^R,\qquad a_J=J\Delta t=0.05,\quad a_h=h\Delta t=0.152219 .
\label{eq:trotter}
\end{align}
All interaction terms share the angle $a_J$ and all field terms the angle $a_h$, so two catalysts serve every rotation. One step contains $180$ rotations by $a_J$ and $100$ by $a_h$, and $R=10^3$ steps contain $2.8\times10^5$ rotations.

\begin{figure}[htbp]
    \centering
    \includegraphics[scale=0.9]{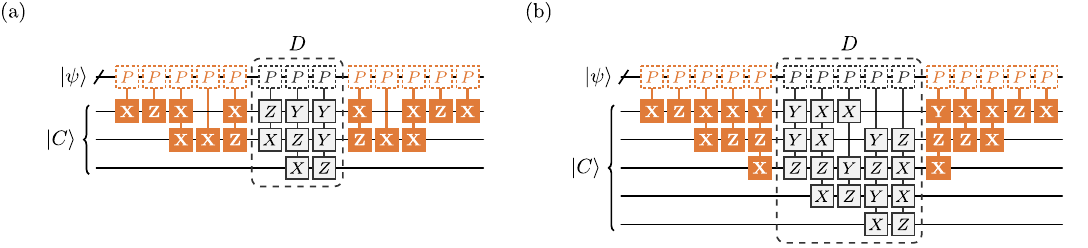}\\[0.8em]
    \begin{minipage}[c]{0.39\textwidth}
        \includegraphics[scale=0.9]{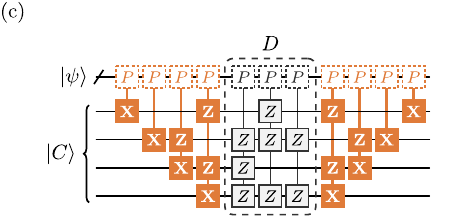}
    \end{minipage}\hspace{0.03\textwidth}
    \begin{minipage}[c]{0.50\textwidth}
        \footnotesize
        \begin{ruledtabular}
        \begin{tabular}{cD{.}{.}{2.0}ccD{.}{.}{2.0}c}
Word & \multicolumn{1}{c}{$t$} & Implemented angle & Qubits & \multicolumn{1}{c}{$n$} & $T_{\mathrm{offline}}$\\
\colrule
(a) & 10 & $0.0499999971$ & 3 & 7 & 152\\
(b) & 10 & $0.1522190005$ & 5 & 31 & 760\\
(c) & 8 & $9.89614196\times10^{-5}$ & 4 & 15 & 139
\end{tabular}
        \end{ruledtabular}
    \end{minipage}
    \caption{Palindrome words of the Ising model [(a) for $a_J$, (b) for $a_h$] and of qDRIFT (c). Each column is a rotation $e^{i\gamma_jP\otimes Q_j}$, applied from left to right, with $\gamma_j=\pi/8$ (orange, one $T$ gate) or $\gamma_j=\pi/4$ (gray, Clifford). $P$ is any Pauli string on the data. Dashed frame: centre word $D$. Table: implemented angle [Eq.~\eqref{eq:fold}], catalyst qubits, and offline cost at $\delta=10^{-4}$, where gridsynth synthesizes the $n$ rotations of Eq.~\eqref{eq:word-offline}.}
    \label{fig:explicit-words}
\end{figure}

Since both angles are known, we choose the best word for each of them. The ten-$T$ words (a) and (b) in Fig.~\ref{fig:explicit-words} reach $a_J$ and $a_h$ to within $2.9\times10^{-9}$ and $5.1\times10^{-10}$, and their catalysts have three and five qubits. We checked that seven rotations suffice to prepare the catalyst of (a). The angle errors of all rotations add up to at most $5.8\times10^{-4}$. An infidelity of $10^{-4}$ is sufficient for each catalyst, because it enters the total error only once. The total error relative to $U_R$ is then at most $5.8\times10^{-4}+2\times10^{-4}<10^{-3}$. The Trotter error of $U_R$ itself is the same for every method and not included.

Without a catalyst, a total error of $10^{-3}$ leaves $3.6\times10^{-9}$ for each rotation. This takes $19.7$ $T$ gates per rotation with mixed fallback synthesis, and \resGsAvg{} on average with the ancilla-free algorithm gridsynth~\cite{RossSelinger2016,pygridsynth}. A catalytic rotation takes ten. The two catalysts together cost $912$ $T$ gates (table in Fig.~\ref{fig:explicit-words}), i.e., $0.003$ per rotation. By Eq.~\eqref{eq:break-even}, about $94$ rotations repay them, which is a third of a single Trotter step.

\subsubsection{Randomized product formulas: one catalyst}\label{sm:qdrift}
In a Trotter circuit, a Hamiltonian $H=\sum_jh_jP_j$ with many different coefficients would need many catalysts. The qDRIFT formula~\cite{Campbell2019} needs only one. With $\lambda=\sum_j|h_j|$, it replaces the evolution $e^{-iH\mathcal T}$ over a time $\mathcal T$ by a random product of $N$ rotations,
\begin{align}
V=\prod_{k=1}^{N}e^{-i\tau\,\mathrm{sgn}(h_{j_k})P_{j_k}},\qquad \tau=\frac{\lambda\mathcal T}{N},
\label{eq:qdrift}
\end{align}
where each index $j_k$ is drawn independently with probability $|h_j|/\lambda$. The coefficients determine how often each term is drawn, while the angle $\tau$ is the same for all terms. By Eq.~\eqref{eq:cache-rotation}, a single catalyst therefore serves all rotations, whatever the Hamiltonian.

The average over the random choices approximates the evolution up to an error in diamond distance of about~\cite{Campbell2019}
\begin{align}
\frac{2\lambda^2\mathcal T^2}{N}=2\lambda\mathcal T\,\tau .
\label{eq:qdrifterr}
\end{align}
A tolerated error $\eps$ thus only sets an upper limit on the angle, $\tau\le\tau_0:=\eps/(2\lambda\mathcal T)$. We set $\tau$ to an angle $\tau_c\le\tau_0$ that a palindrome word implements exactly. The rotations then have no synthesis error, which leaves only the error of the formula and the infidelity of the catalyst. The $N=\lambda\mathcal T/\tau_c$ rotations with $t$ $T$ gates each take
\begin{align}
tN=t\,\frac{\tau_0}{\tau_c}\,\frac{2\lambda^2\mathcal T^2}{\eps}
\label{eq:qdcat}
\end{align}
$T$ gates in total, where $2\lambda^2\mathcal T^2/\eps=\lambda\mathcal T/\tau_0$ is the number of rotations at the largest step $\tau_0$. If $\lambda\mathcal T/\tau_c$ is not an integer, we round $N$ down. This omits an evolution that changes the result by less than $\tau_c$ in diamond distance.

Table~\ref{tab:qdcost} compares this with mixed fallback synthesis, whose synthesis errors have to be covered by the same $\eps$. The catalytic rotations take $7$ to $10$ $T$ gates, and the total $T$-count is about a third of that with mixed fallback synthesis. For example, $\lambda\mathcal T=100$ and $\eps=0.02$ give $\tau_0=10^{-4}$. The eight-$T$ word (c) in Fig.~\ref{fig:explicit-words} provides the exact angle $\tau_c\approx0.99\,\tau_0$. The simulation then has $1.0\times10^6$ rotations and $8.1\times10^6$ $T$ gates, and its catalyst adds only $139$ at $\delta=10^{-4}$. The error of the formula, the rounding of $N$ and the infidelity of the catalyst together stay below $\eps$, since $2\lambda\mathcal T\,\tau_c+\tau_c+\delta<0.02$. Mixed fallback synthesis takes $21$ $T$ gates per rotation and $2.2\times10^7$ in total.

\begin{table}[htbp]
\caption{Total number of $T$ gates of a qDRIFT simulation in units of $2\lambda^2\mathcal T^2/\eps$, the number of rotations at the largest step $\tau_0=\eps/(2\lambda\mathcal T)$. Catalytic: Eq.~\eqref{eq:qdcat} with the best word of at most ten $T$ gates. Mixed fallback: mean $T$-count of Ref.~\cite{Kliuchnikov2023}, with $\eps$ divided between the formula and the synthesis such that the total is smallest.}\label{tab:qdcost}
\centering
\begin{minipage}{0.6\textwidth}
\begin{ruledtabular}
\begin{tabular}{cD{.}{.}{2.0}cD{.}{.}{2.1}D{.}{.}{2.1}}
$\tau_0$ & \multicolumn{1}{c}{$t$} & $\tau_c/\tau_0$ & \multicolumn{1}{c}{Catalytic} & \multicolumn{1}{c}{Mixed fallback}\\
\colrule
$3\times10^{-4}$ & 7 & 0.91 & 7.7 & 20.0\\
$1\times10^{-4}$ & 8 & 0.99 & 8.1 & 21.8\\
$1\times10^{-5}$ & 9 & 1.00 & 9.0 & 25.4\\
$1\times10^{-6}$ & 9 & 1.00 & 9.0 & 29.0\\
$1\times10^{-7}$ & 10 & 0.97 & 10.3 & 32.6
\end{tabular}
\end{ruledtabular}
\end{minipage}
\end{table}

\section{A \texorpdfstring{$\theta$}{theta}-cache with optimal scaling from a tight-binding chain}\label{sm:design}
This section proves Theorem~3 of the Letter: for every target angle and every accuracy $\varepsilon$, there is an explicit catalytic circuit with $O(\sqrt{\log_2(1/\varepsilon)})$ $T$ gates, which matches the lower bound of the Letter up to a constant factor. The construction gives both parts of the $\theta$-cache: the circuit $M$, whose $T$-count is the online cost (Sec.~\ref{sm:online-cost}), and a preparation of the catalyst, whose $T$-count is the offline cost (Sec.~\ref{sm:offline-cost}).
As in Sec.~\ref{sm:kick}, we keep $M=\mathrm{diag}(W,W^\dagger)$ and construct the unitary $W$ by block-encoding a 1-dimensional tight-binding Hamiltonian $H$ with the following three properties:
\begin{enumerate}
    \item While each entry of $H$ has the precision $2^{-k}$, the precision of the eigenvalues of $H$ is amplified to $2^{-kL}$, where $L$ is the number of sites of the chain.
    \item The block-encoding of $H$ into a Hermitian unitary $S$ can be implemented with $O(k) + O(L)$ $T$ gates.
    \item The ground state of $-H$, which relates to the catalyst $\ket{C}$, is localized. The catalyst can thus be prepared with infidelity $\delta$ using $O(\log(1/\delta))$ $T$ gates, independently of $\varepsilon$ and without measurements (Lemma~\ref{lemma:offline-cost}). 
\end{enumerate}
We do not optimize the constant of this preparation cost.

\begin{figure}[htbp]
    \centering
    \begin{minipage}[c]{0.58\textwidth}
        \centering
        \includegraphics[width=\linewidth]{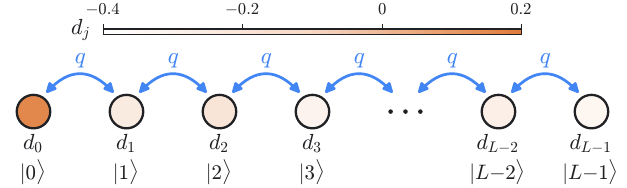}
    \end{minipage}\hspace{0.2em}
    \begin{minipage}[c]{0.38\textwidth}
        \begin{align}
        H=
        \begin{pmatrix}
        d_0&q&&&\\
        q&d_1&q&&\\
        &q&d_2&\ddots&\\
        &&\ddots&\ddots&q\\
        &&&q&d_{L-1}
        \end{pmatrix}
        \label{eq:tri_matrix}
        \end{align}
    \end{minipage}
    \caption{The matrix $H$ in Eq.~\eqref{eq:tri_matrix} as a tight-binding chain with on-site energies $d_j$ and hopping $q$. The colors show the $d_j$ for $s=3$, $L=8$ and $\beta=\pi/16$.}
    \label{fig:tight-binding-chain}
\end{figure}

\subsection{Hamiltonian with amplified precision}
For the target angle $\theta$, we first fold it into the region $[0, \pi/8]$ through
$\theta=k{\pi}/{4}\pm\beta$ for $0\leq\beta\leq{\pi}/{8}$. Since $P(k\pi/4)$ is a Clifford gate and $P(-\beta)=XP(\beta)X$, it suffices to synthesize $P(\beta)$.
To reach this target, we first encode $x = \sin\beta$ into a tight binding Hamiltonian
of a particle hopping on a chain of $L$ sites; see Fig.~\ref{fig:tight-binding-chain}.
The same Hamiltonian can be written
\begin{align}\label{eq:tri_matrix_2}
H= \sum_{j=0}^{L-1} d_j \ket{j}\!\bra{j} + q \sum_{j = 0}^{L-2} \left(\ket{j}\!\bra{j+1} + \ket{j+1}\!\bra{j}\right).
\end{align}
Here $q=2^{-s}$ and $d_j \in q^2 \mathbb{Z}$ for an integer $s\geq3$. 
This means that the precision of every component of $H$ is at least $2^{-2s}$.
The matrix size $L\geq2$ is chosen independently of $s$, and the diagonal entries are defined by the recursion
\begin{align}\label{eq:tri_terms}
r_0&=x, \quad d_j=q^2\left\lfloor \frac{r_j}{q^2}\right\rfloor-2q^2, \quad
p_j=r_j-d_j, \quad
r_{j+1}=x-\frac{q^2}{p_j}.
\end{align}
This recursive definition ensures that the precision of the eigenvalues of $H$ improves exponentially with the number of sites $L$ (Lemma~\ref{lemma:spectral-approximation}). To show this, we first give a useful decomposition of $xI_L - H$, where $I_L$ is the $L\times L$ identity matrix.

\begin{lemma}[Factorization of $xI_L-H$]\label{lemma:diagonalizability}
    $xI_L - H = FDF^{\mathsf{T}}$ with the matrices
\begin{align}
    F=
\begin{pmatrix}
1&&&&\\
-q/{p_0}&1&&&\\
&-q/{p_1}&1&&\\
&&\ddots&\ddots&\\
&&&-q/{p_{L-2}}&1
\end{pmatrix} , \quad D = \begin{pmatrix}
    p_0&&&&\\
    &p_1&&&\\
    &&p_2&&\\
    &&&\ddots&\\
    &&&&p_{L-1}
    \end{pmatrix} 
\end{align}
\end{lemma}
\begin{proof}
In the basis $\{\ket{j}\}_{j=0}^{L-1}$, we have
\begin{align}
    D = \sum_{j=0}^{L-1} p_j \ket{j}\!\bra{j}, \quad F = \sum_{j=0}^{L-1}\ket{j}\!\bra{j} - \sum_{j = 0}^{L-2}(q/p_j)\ket{j+1}\!\bra{j}.
\end{align}
Direct calculation shows that
\begin{align}
    FDF^{\mathsf{T}} &= \left(\sum_{j=0}^{L-1}\ket{j}\!\bra{j} - \sum_{j = 0}^{L-2}(q/p_j)\ket{j+1}\!\bra{j}\right) \left(\sum_{k=0}^{L-1} p_k \ket{k}\!\bra{k}\right) \left(\sum_{j'=0}^{L-1}\ket{j'}\!\bra{j'} - \sum_{j' = 0}^{L-2}(q/p_{j'})\ket{j'}\!\bra{j'+1}\right) \\
    &= \sum_{k=0}^{L-1} p_k \ket{k}\!\bra{k} - \sum_{k=0}^{L-2} q \left(\ket{k}\!\bra{k+1} + \ket{k+1}\!\bra{k}\right) + \sum_{k = 0}^{L-2} (q^2/p_k) \ket{k+1}\!\bra{k+1}\\
    &= p_0 \ket{0}\!\bra{0} + \sum_{k=1}^{L-1} (p_k + q^2/p_{k-1}) \ket{k}\!\bra{k} - q\sum_{k=0}^{L-2}  \left(\ket{k}\!\bra{k+1} + \ket{k+1}\!\bra{k}\right)
\end{align}
By Eq.~\eqref{eq:tri_terms}, $p_0 = r_0 - d_0$ and for $k=1,\ldots,L-1$,
$p_k + q^2/p_{k-1} = r_k - d_k + q^2/p_{k-1} = x - d_k$.
By the definition in Eq.~\eqref{eq:tri_matrix_2}, we have
\begin{align}
    FDF^{\mathsf{T}} = (r_0-d_0) \ket{0}\!\bra{0} + x \sum_{k=1}^{L-1} \ket{k}\!\bra{k} + d_0 \ket{0}\!\bra{0} - H = xI_L - H.
\end{align}
Here in the last equality, we use $x = r_0$.
\end{proof}

Notice that
$p_j=r_j-q^2\lfloor r_j/q^2\rfloor+2q^2=q^2\left(
{r_j}/{q^2}-\left\lfloor{r_j}/{q^2}\right\rfloor+2
\right) \in [2q^2,3q^2)$,
where we use the fact that $y - \lfloor y\rfloor \in [0,1)$ for any $y \in \mathbb{R}$.
Together with Lemma~\ref{lemma:diagonalizability}, this first shows that 
\begin{align}\label{eq:positivity}
   \forall v\neq0, \; v^{\mathsf T}(xI_L - H)v = (F^{\mathsf T}v)^{\mathsf T}D(F^{\mathsf T}v) > 0 \quad \Rightarrow \quad  xI_L -H \succ 0,
\end{align}
since $D$ has positive diagonal entries and $F$ is invertible.
Furthermore, this Hamiltonian approximates the target angle $\beta$ with high precision, as shown by the following lemmas.
\begin{lemma}[Spectral approximation]\label{lemma:spectral-approximation}
    The largest eigenvalue $\lambda_1(H)$ of $H$ approximates $x = \sin \beta$ as
    \begin{align}\label{eq:approx_spectrum}
        0<x-\lambda_{1}(H) \leq 3q^2(3q)^{2(L-1)}
    \end{align}
\end{lemma}
\begin{proof}
    We use that
    \begin{align}
        x - \lambda_1(H) =  x - \max_{v} \frac{v^T H v}{v^T v} = \min_{v} \frac{v^T (xI_L - H) v}{v^T v} \leq \frac{z^T FDF^{\mathsf{T}} z}{z^T z},
    \end{align}
for any nonzero $L$-dimensional vector $z$. Since
$F^{\mathsf T}z=\left(
z_0-(q/{p_0})z_1,
\cdots,
z_{L-2}-(q/{p_{L-2}})z_{L-1},
z_{L-1}\right)$,    
we set $z_0 = 1$ and $z_{j+1}=({p_j}/{q})z_j$ to keep only the boundary term. We conclude that
\begin{align}
z^{\mathsf T}FDF^{\mathsf{T}}z =\sum_{j=0}^{L-2}p_j \left(z_j-\frac q{p_j}z_{j+1}\right)^2 + p_{L-1}z_{L-1}^2 =  p_{L-1}z_{L-1}^2.
\end{align}
Since $2q^2\leq p_j<3q^2$, we conclude that $z_{L-1} = \left(\prod_{j = 0}^{L-2} (p_j/q)\right) z_0 \leq (3q)^{L-1}$. Since $z^Tz \geq z_0^2 = 1$, we conclude that
\begin{align}
    x - \lambda_1(H) \leq p_{L-1}z_{L-1}^2 \leq 3q^2 (3q)^{2(L-1)},
\end{align}
where in the second inequality, we use $p_{L-1} \leq 3q^2$ and $z_{L-1} \leq (3q)^{L-1}$. The lower bound $0<x-\lambda_1(H)$ is Eq.~\eqref{eq:positivity}.
\end{proof}

Since $3q<4q=2^{-(s-2)}$, the right-hand side is below $2^{-2(s-2)L}$, i.e., every row of $H$ adds at least $2(s-2)$ bits to the accuracy.

\subsection{Block encoding of the Hamiltonian}
Since every entry of $H$ has finite precision, i.e., is an integer multiple of $q^2=2^{-2s}$, we can block encode $H$ exactly into a larger Hermitian unitary $S$ through a linear combination of unitaries~\cite{LowChuang2019,Babbush2018}. 
We start from the decomposition
$H=\sum_{j=0}^{L-1}d_j\ket j\!\bra j+q\sum_{j=0}^{L-2}\left(\ket j\!\bra{j+1}+\ket{j+1}\!\bra j\right)$
in Eq.~\eqref{eq:tri_matrix}. For $a\in\{0,1\}$, define
\begin{align}\label{eq:def_S_a}
    S_a=I_L + \sum_{\substack{0\leq j\leq L-2\\
    j\equiv a \mathrm{~mod~} 2}} \left(\ket{j}\!\bra{j+1} + \ket{j+1}\!\bra{j}-\ket{j}\!\bra{j} - \ket{j+1}\!\bra{j+1}
    \right).
\end{align}
        Each $S_a$ swaps disjoint pairs of adjacent
        sites and fixes all unmatched sites.
        Hence $S_a=S_a^\dagger$ and $S_a^2=I_L$.
        Expanding the sum gives
    $S_0+S_1=\sum_{j=0}^{L-2}\left(\ket j\!\bra{j+1}+\ket{j+1}\!\bra j\right)+\ket0\!\bra0+\ket{L-1}\!\bra{L-1}$.        
    Defining
    $\widetilde d_j=d_j-q(\delta_{j,0}+\delta_{j,L-1})$,
    we obtain 
    \begin{align}\label{eq:H_decomposition}
        H=q(S_0+S_1)+\sum_{j=0}^{L-1}\widetilde d_j\ket j\!\bra j .
    \end{align}
    Since $d_0=x-p_0$ and $d_j=x-{q^2}/{p_{j-1}}-p_j$ for $j\geq1$, where $0\leq x\leq\sin(\pi/8)$ and $2q^2\leq p_j<3q^2$, we conclude that
\begin{align}\label{eq:digit-bound}
-(1-2q)\leq-\frac12-3q^2-q<\widetilde d_j<x<1-2q,
\end{align}
where the first and the last inequality use $q\leq1/8$.

To block encode $H$ without a rescaling, the weights of the combination have to be non-negative and sum to one. The operators $S_0$ and $S_1$ have the weight $q$ each, so the weight $1-2q$ remains for the diagonal part. 
So we use the labels $e_0$ and $e_1$ to carry $S_0$ and $S_1$, respectively. The other $3s-1$ labels $\ell$ form the set 
\begin{align}\label{eq:labels}
    \mathcal D := \{a_2, \cdots a_{s-1}\} \cup  \{b_2, \cdots b_{2s+1}\} \cup \{b_*\}.
\end{align}
We set up positive weights $w_{e_0}$, $w_{e_1}$ and $w_\ell$ for each $\ell \in \mathcal D$ as follows:
\begin{align}\label{eq:dyadic-weights}
    w_{e_0}=w_{e_1}=q = 2^{-s}, \qquad
    w_{a_k}=2^{-k} \;\; (2\leq k\leq s-1), \qquad
    w_{b_k}=2^{-k} \;\; (2\leq k\leq 2s+1), \qquad
    w_{b_*}=2^{-(2s+1)}.
\end{align}
By definition, the weights of $b_2,\ldots,b_{2s+1},b_*$ sum to $1/2$ and those of $a_2,\ldots,a_{s-1}$ to $1/2-2q$, so $\sum_{\ell\in\mathcal D}w_\ell=1-2q$ and all the weights sum to one.
We then show in Lemma~\ref{lemma:signs} that every diagonal entry $\widetilde d_j$ is the sum of the weights in $\mathcal D$ with suitable signs.

\begin{lemma}[Signs of the diagonal entries]\label{lemma:signs}
    For $s\geq3$ and $L\geq2$, every $\widetilde d_j$ has the decomposition 
    \begin{align}
    \widetilde d_j = \sum_{\ell\in\mathcal D}w_\ell\sigma_{j,\ell},
    \end{align}
    where $\sigma_{j,\ell}\in\{+1,-1\}$ are signs and $\ell$ runs over the $3s-1$ labels of $\mathcal D$ in Eq.~\eqref{eq:labels}.
\end{lemma}
\begin{proof}
Let $\tau_j=+1$ if $\widetilde d_j\geq0$ and $\tau_j=-1$ otherwise, so that $\widetilde d_j=\tau_j|\widetilde d_j|$, and let $y_j=(1-2q-|\widetilde d_j|)/2$. Since $|\widetilde d_j|\leq1-2q$ by Eq.~\eqref{eq:digit-bound}, we have $0\leq y_j\leq1/2-q$. Since $1$, $q$ and $\widetilde d_j$ are integer multiples of $q^2$, $y_j$ is an integer multiple of $q^2/2=2^{-(2s+1)}$. As $y_j<1/2$, it has the binary expansion $y_j=\sum_{k=2}^{2s+1}c_{j,k}2^{-k}$ with $c_{j,k}\in\{0,1\}$. We set $\sigma_{j,b_k}=\tau_j(-1)^{c_{j,k}}$ and $\sigma_{j,a_k}=\sigma_{j,b_*}=\tau_j$. Since $(-1)^c=1-2c$ for $c\in\{0,1\}$ and $\sum_{\ell\in\mathcal D}w_\ell=1-2q$, we conclude that
\begin{align}
    \sum_{\ell\in\mathcal D}w_\ell\sigma_{j,\ell}
    &=w_{b_*} \sigma_{j,b_*} + \sum_{k =2}^{s-1} w_{a_k} \sigma_{j,a_k} + \sum_{k =2}^{2s+1} w_{b_k} \sigma_{j,b_k} 
    = 2^{-2s-1} \tau_j + \sum_{k =2}^{s-1} 2^{-k} \tau_j + \sum_{k =2}^{2s+1} 2^{-k}\tau_j (1 - 2c_{j,k})\\
    &= \tau_j  \left[2^{-2s-1} + \sum_{k =2}^{s-1} 2^{-k}  + \sum_{k =2}^{2s+1} 2^{-k} - 2\sum_{k =2}^{2s+1} 2^{-k}c_{j,k}\right] = \tau_j  \left[1/2 +\sum_{k =2}^{s-1} 2^{-k} - 2\sum_{k =2}^{2s+1} 2^{-k}c_{j,k}\right]\\
    &=\tau_j\Bigl(1-2^{-s+1}-2\sum_{k=2}^{2s+1}c_{j,k}2^{-k}\Bigr)
    =\tau_j(1-2q-2y_j)=\tau_j|\widetilde d_j|=\widetilde d_j ,
\end{align}
which proves the lemma.
\end{proof}

Here $\tau_j$ is the sign of $\widetilde d_j$ and the labels $b_k$ carry the binary digits of $y_j$. The labels $a_k$ and $b_*$ always carry the sign $\tau_j$, and they only fill the total weight up to $1-2q$. With $Z_\ell=\sum_{j=0}^{L-1}\sigma_{j,\ell}\ket j\!\bra j$, Eq.~\eqref{eq:H_decomposition} and Lemma~\ref{lemma:signs} give
\begin{align}\label{eq:H_lcu}
    H= qS_0+qS_1+\sum_{j =0}^{L-1}\sum_{\ell\in\mathcal D}w_\ell \sigma_{j,\ell} \ket{j}\!\bra{j} = w_{e_0}S_0+w_{e_1}S_1+\sum_{\ell\in\mathcal D}w_\ell Z_\ell.
\end{align}
This is a combination of the Hermitian unitaries $S_0$, $S_1$ and $Z_\ell$ with non-negative weights that sum to one.
We now assign the $3s+1$ labels to the $3s+1$ ancilla basis states $\{\ket{e_0}, \ket{e_1}\} \cup \{\ket{\ell}\}_{\ell \in \mathcal{D}}$. 
With the square roots of the weights as the amplitudes of a superposition of these basis states, we construct the block encoding of $H$ in Lemma~\ref{lemma:block-encoding}.

\begin{lemma}[Exact block encoding]\label{lemma:block-encoding}
    For $s\geq3$ and $L\geq 2$, let $U_\chi$ be a unitary on the ancilla register with $|\bra{e_a}U_\chi\ket{e_0}|^2=w_{e_a}$ for $a=0,1$ and $|\bra{\ell}U_\chi\ket{e_0}|^2=w_\ell$ for all $\ell\in\mathcal D$. We have $H=(\bra{e_0}\otimes I_L)S(\ket{e_0}\otimes I_L)$, where
    \begin{align}\label{eq:select}
        S=(U_\chi^\dagger\otimes I_L)\,\Sigma\,(U_\chi\otimes I_L), \quad
        \Sigma=\ket{e_0}\!\bra{e_0}\otimes S_0+\ket{e_1}\!\bra{e_1}\otimes S_1+\sum_{\ell\in\mathcal D}\ket{\ell}\!\bra{\ell}\otimes Z_\ell,
    \end{align}
    are both Hermitian unitaries with $S^2 = \Sigma^2 = I$.
    Here $I_L$ is the identity on the $L$ sites, and $I$ is the identity on the whole space of dimension $(3s+1)L$.
\end{lemma}
\begin{proof}
Since $S_a=S_a^\dagger$, $S_a^2=I_L$ and the same holds for every $Z_\ell$, we have $\Sigma=\Sigma^\dagger$ and $\Sigma^2=I$, so $S$ is a Hermitian unitary.
Write $\ket\chi=U_\chi\ket{e_0}=\chi_{e_0}\ket{e_0}+\chi_{e_1}\ket{e_1}+\sum_{\ell\in\mathcal D}\chi_\ell\ket\ell$ with $|\chi_{e_a}|^2=w_{e_a}$ for $a=0,1$ and $|\chi_\ell|^2=w_\ell$ for $\ell\in\mathcal D$. Since $\Sigma$ is diagonal in this basis of the ancilla register, we conclude that for any $j,k$,
\begin{align}
    \bra{e_0}\bra k S\ket{e_0}\ket j
    &=\bra{\chi}\bra k\Sigma\ket{\chi}\ket j =|\chi_{e_0}|^2\bra kS_0\ket j+|\chi_{e_1}|^2\bra kS_1\ket j+\sum_{\ell\in\mathcal D}|\chi_\ell|^2\bra kZ_\ell\ket j
    =\bra k H\ket j,
\end{align}
where in the last equality, we use Eq.~\eqref{eq:H_lcu}.
This shows $H=(\bra{e_0}\otimes I_L)S(\ket{e_0}\otimes I_L)$, which proves the lemma.
\end{proof}

\subsection{The circuit \texorpdfstring{$M$}{M} and the catalyst from qubitization}
Let $\Pi=\ket{e_0}\!\bra{e_0}\otimes I_L$, $R=2\Pi-I$ and $W=SR$. Since both $S$ and $R$ are Hermitian unitaries, $W$ is a product of two reflections, and the eigenvalues of $H$ become the eigenphases of $W$ through qubitization~\cite[Corollary~9]{LowChuang2019}.
We show this explicitly in Lemma~\ref{lemma:qubitization} below.

\begin{lemma}[Qubitization]\label{lemma:qubitization}
    If $H\ket v=\lambda\ket v$ for a unit vector $\ket v$ with $|\lambda|<1$, and $\ket u=\ket{e_0}\ket v$, then
    $W\ket{C_\pm}=e^{\pm i\arccos\lambda}\ket{C_\pm}$, where
    \begin{align}\label{eq:def_w_C}
        |w\rangle= \frac{S|u\rangle-\lambda|u\rangle}{\sqrt{1-\lambda^2}}, \quad |C_\pm\rangle=
        \frac{|u\rangle\mp i|w\rangle}{\sqrt2}.
    \end{align}
\end{lemma}
\begin{proof}
By Lemma~\ref{lemma:block-encoding}, we have 
\begin{align}
    \Pi S\ket u = \left(\ket{e_0}\!\bra{e_0}\otimes I_L\right) S \left(\ket{e_0}\!\bra{e_0}\otimes I_L\right) \ket{e_0} \ket{v} = \ket{e_0}\otimes H\ket v=\lambda\ket u.
\end{align}
Combining with $\Pi\ket u=\ket u$, we conclude that $\Pi\ket w \propto (\Pi S)\ket{u} - \lambda \ket{u} =0$, and hence
\begin{align}\label{eq:R_on_uw}
    R\ket u=(2\Pi - I)\ket u =\ket u, \quad R\ket w= (2\Pi - I)\ket w = -\ket w.
\end{align}
This also shows $\braket{u}{w}=\bra{u}\Pi\ket{w}=0$. By the definition of $\ket w$ in Eq.~\eqref{eq:def_w_C} and $S^2=I$, we have
\begin{align}\label{eq:S_on_uw}
    S\ket u=\lambda\ket u+\sqrt{1-\lambda^2}\,\ket w, \quad
    S\ket w=\frac{\ket u-\lambda S\ket u}{\sqrt{1-\lambda^2}}=\sqrt{1-\lambda^2}\,\ket u-\lambda\ket w.
\end{align}
Since $S\ket u$ is a unit vector, the first equality implies $\braket{w}{w}=1$, so $\ket{C_\pm}$ are normalized.
Combining Eq.~\eqref{eq:R_on_uw} and Eq.~\eqref{eq:S_on_uw}, $W=SR$ preserves the subspace spanned by $\{\ket u,\ket w\}$ and acts on it as a rotation:
\begin{align}
    W\ket u=\lambda\ket u+\sqrt{1-\lambda^2}\,\ket w, \quad
    W\ket w=-\sqrt{1-\lambda^2}\,\ket u+\lambda\ket w.
\end{align}
Direct calculation shows that
\begin{align}
    W\ket{C_\pm}
    &=\frac{1}{\sqrt2}\left[\left(\lambda\pm i\sqrt{1-\lambda^2}\right)\ket u+\left(\sqrt{1-\lambda^2}\mp i\lambda\right)\ket w\right] \\
    &=\left(\lambda\pm i\sqrt{1-\lambda^2}\right)\frac{\ket u\mp i\ket w}{\sqrt2}
    =e^{\pm i\arccos\lambda}\ket{C_\pm},
\end{align}
which proves the lemma.
\end{proof}

Now we use the generalized phase kickback to write this eigenphase on the data qubit. Since $W^\dagger\ket{C_\pm}=e^{\mp i\arccos\lambda}\ket{C_\pm}$, for any $\ket\psi=a\ket0+b\ket1$, the unitary $M=\mathrm{diag}(W,W^\dagger)$ satisfies
\begin{align}\label{eq:qubitization-kickback}
    M\ket\psi\ket{C_\pm}
    =\left(e^{\pm i\arccos\lambda}a\ket0+e^{\mp i\arccos\lambda}b\ket1\right)\ket{C_\pm}
    =P(\pm\arccos\lambda)\ket\psi\ket{C_\pm}.
\end{align}
Since $-\arccos\lambda=\arcsin\lambda-\pi/2$, the catalyst $\ket{C_-}$ gives the desired rotation $P(\arcsin\lambda)$ up to the Clifford gate $P(-\pi/2)=-iZ$. This leads to the following lemma.

\begin{lemma}[Catalytic synthesis from block encoding]
    \label{lemma:block-to-catalysis}
    Let $0\leq\beta\leq\pi/8$, $\lambda=\lambda_1(H)$, and $\widehat\beta=\arcsin\lambda$ where $H$ is constructed from $\beta$ following Eq.~\eqref{eq:tri_matrix} and Eq.~\eqref{eq:tri_terms} with $s \geq 3$ and $L \geq 2$.
    With the catalyst $\ket{C_-}$ in Eq.~\eqref{eq:def_w_C}, the circuit $M$
    implements $P(\widehat\beta - \pi/2)$ exactly and returns the catalyst
    unchanged. The implemented angle satisfies
    \begin{align}
        0<\beta-\widehat\beta<2^{-2(s-2)L-2}.
    \end{align}
    \end{lemma}
    
    \begin{proof}
    We first locate the implemented angle. With $x=\sin\beta$,
    Lemma~\ref{lemma:spectral-approximation} gives
    \begin{align}
        0<x-\lambda
        \leq 3q^2(3q)^{2(L-1)}
        =q(3q)^{2L-1}<q,
    \end{align}
    since $s\geq 3$ and $3q=3 \times 2^{-s}\leq 3/8$.
    Thus $-q < \lambda -x \leq \lambda<x\leq\sin(\pi/8)$, where $\lambda < x$ by Eq.~\eqref{eq:approx_spectrum}.
    As $-\sin(\pi/8) < -1/8 \leq -q$, we have $|\lambda|<\sin(\pi/8)$
    and hence $-\pi/8<\widehat\beta<\beta\leq\pi/8$.
    By Lemma~\ref{lemma:qubitization} and
    Eq.~\eqref{eq:qubitization-kickback}, $M$ applies
    $P(-\arccos\lambda) = P(\widehat{\beta} - \pi/2)$ to the data qubit for $\widehat\beta=\arcsin\lambda$ and leaves
    $\ket{C_-}$ unchanged. 
    It remains to convert the spectral error into an angle error.
    On $[-\pi/8,\pi/8]$ the slope of sine is at least
    $\cos(\pi/8)>\cos(\pi/6)=\sqrt{3}/2$.
    The mean value theorem therefore gives
        \begin{align}\label{eq:angle-error}
        \beta-\widehat\beta \leq \frac{2}{\sqrt{3}}
        (\sin\beta-\sin\widehat\beta) =\frac{2}{\sqrt{3}}(x-\lambda)
        \leq 2\sqrt{3}\,q^2(3q)^{2(L-1)} <4q^2(4q)^{2(L-1)}
        =\frac{(4q)^{2L}}{4}
        =2^{-2(s-2)L-2}.
        \end{align}
    The last line rounds the constants up to powers of two
    to make the dependence on $s$ and $L$ explicit.
    \end{proof}

Lemma~\ref{lemma:block-to-catalysis} gives a catalytic synthesis of $P(\beta)$ with accuracy $2^{-2(s-2)L-2}$. 
The same bound holds in operator norm because $\|P(\beta)-P(\widehat\beta)\| =2\sin((\beta-\widehat\beta)/2)\leq\beta-\widehat\beta$.
To reach the accuracy $\varepsilon$ in terms of the operator norm, it suffices to take $2(s-2)L\geq\log_2(1/\varepsilon)$, which only constrains the product of $s-2$ and $L$. Now we count the online and offline $T$-gate cost of this construction. Both are linear in $s$ and $L$.

\subsection{The online cost}\label{sm:online-cost}
\begin{figure}[htbp]
    \centering
    \includegraphics[width=\linewidth]{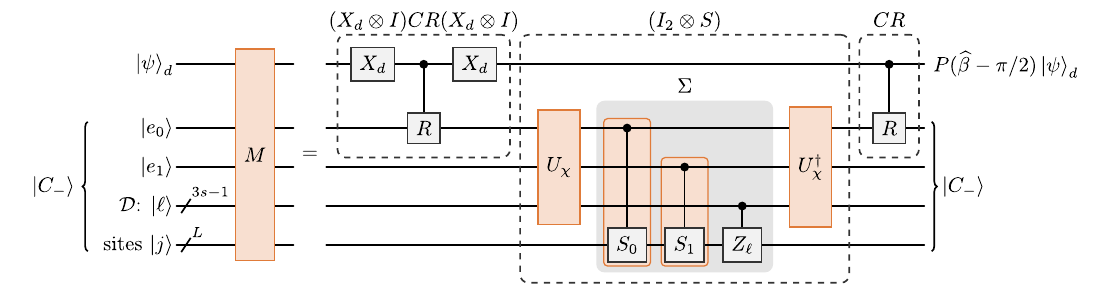}
    \caption{
    The decomposition of $M$ as a circuit, with $S=U_\chi^\dagger\Sigma U_\chi$ of Eq.~\eqref{eq:select} drawn in full. The catalyst is in the one-hot form introduced below, where $\ket\ell$ stands for the labels $\ell\in\mathcal D$. The controlled $Z_\ell$ stands for one such gate for each $\ell\in\mathcal D$. Only the orange boxes contain $T$ gates.
    }
    \label{fig:circuit-M}
\end{figure}

The online cost is the $T$-count of $M= \mathrm{diag}(W,W^{\dagger})$. As shown in Fig.~\ref{fig:circuit-M}, the two blocks $W=SR$ and $W^\dagger=RS$ act on the tensor product of the $3s+1$ ancilla basis states $\{\ket{e_0}, \ket{e_1}\} \cup \{\ket{\ell}\}_{\ell \in \mathcal{D}}$ of Eq.~\eqref{eq:labels} and the $L$ site basis states $\{\ket{j}\}_{j=0}^{L-1}$.
Since $S$ and $R$ are Hermitian, the circuit $M$ has the decomposition
\begin{align}
M&=\begin{pmatrix}SR&0\\0&RS\end{pmatrix}
=\begin{pmatrix}I&0\\0&R\end{pmatrix}
\begin{pmatrix}S&0\\0&S\end{pmatrix}
\begin{pmatrix}R&0\\0&I\end{pmatrix} = CR \cdot (I_2 \otimes S) \cdot (X_d \otimes I)CR(X_d \otimes I).
\end{align}
Here $S$ is given by Eq.~\eqref{eq:select} and acts on the full space of dimension $(3s+1)L$. 
The gate $CR$ applies $R = 2 \ket{e_0}\!\bra{e_0} \otimes I_L - I_{3s+1}\otimes I_L$, controlled by the data qubit. 
The $T$-count of $M$ thus satisfies $T(M) \leq 2T(CR) + T(S)$.

The two $T$-counts $T(CR)$ and $T(S)$ depend on how the basis states are encoded in qubits.
To reduce the $T$-count, we store both registers in the one-hot form, i.e., $L$ site qubits $\{\ket{j}\}_{j=0}^{L-1}$ with the encoding 
\begin{align}\label{eq:onehot_L}
    \ket{j} \to \ket{\underbrace{0,\,\ldots,\,0}_{j},\, 1,\, \underbrace{0,\,\ldots,\,0}_{L-j-1}} ,\quad  j=0,\ldots,L-1,
\end{align}
and $3s+1$ qubits $\{\ket{e_0}, \ket{e_1}\} \cup \{\ket{\ell}\}_{\ell \in \mathcal{D}}$ with the encoding
\begin{align}
    &\ket{e_0} \to \ket{1,\, \underbrace{0,\,\ldots,\,0}_{3s}}, \qquad  \ket{e_1} \to \ket{0,\, 1,\, \underbrace{0,\,\ldots,\,0}_{3s-1}}, \qquad   \ket{b_*} \to \ket{\underbrace{0,\,\ldots,\,0}_{2},\, 1,\, \underbrace{0,\,\ldots,\,0}_{3s-2}},\label{eq:onehot_ebstar}\\
    &\ket{a_k} \to \ket{\underbrace{0,\,\ldots,\,0}_{k+1},\, 1,\, \underbrace{0,\,\ldots,\,0}_{3s-k-1}}, \quad  2\leq k \leq s-1 , \qquad \ket{b_k} \to \ket{\underbrace{0,\,\ldots,\,0}_{s+k-1},\, 1,\, \underbrace{0,\,\ldots,\,0}_{2s+1-k}}, \quad  2\leq k \leq 2s+1 ,\label{eq:onehot_ab}
\end{align}
where the $3s+1$ qubits are ordered as $e_0,e_1,b_*,a_2,\ldots,a_{s-1},b_2,\ldots,b_{2s+1}$.
Each register then carries exactly one $\ket1$, which we picture as a particle sitting on one of the wires. The gates $S$ and $R$ only move the particles or change the sign, and it suffices that their circuits act correctly on these one-hot states. 
In this picture, the reflection $R$ only asks whether the ancilla particle is on the wire $e_0$.

\begin{lemma}[Cost of the reflection]\label{lemma:cost-reflection}
    In the encoding of Eqs.~\eqref{eq:onehot_L}--\eqref{eq:onehot_ab}, $CR$ is a Clifford gate, i.e., $T(CR)=0$.
\end{lemma}
\begin{proof}
Let $Z_{e_0}$ be the Pauli $Z$ on the ancilla wire $e_0$, which gives $-1$ if the particle is on this wire and $+1$ otherwise. Thus $R=2\Pi-I=-Z_{e_0}$. Controlled by the data qubit $d$, this is the product of $Z_d$ and the $CZ$ gate between $d$ and this wire. 
\end{proof}

\begin{figure}[htbp]
    \centering
    \includegraphics[width=0.82\linewidth]{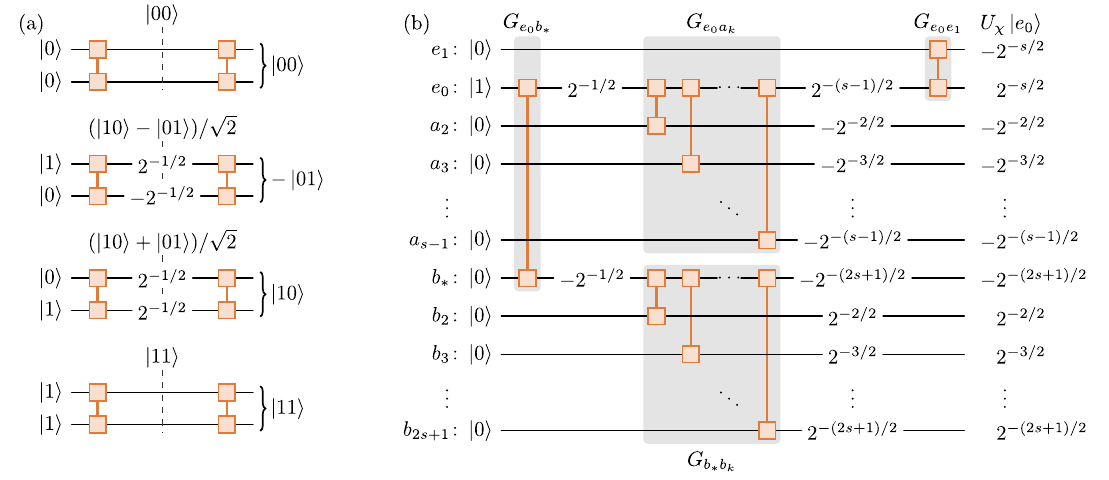}
    \caption{
    (a) The beam splitter $G_{ab}$, applied twice to the four basis states of the wires $a$ and $b$. The state after the first $G_{ab}$ is given above the dashed line, and its amplitudes are written on the wires.
    (b) The cascade $U_\chi$, with the amplitudes of the one-hot states in Eqs.~\eqref{eq:onehot_ebstar}-\eqref{eq:onehot_ab} written in the same way. The shaded groups are the steps in the proof of Lemma~\ref{lemma:cost-uchi}.
    }
    \label{fig:dyadic-cascade}
\end{figure}

It remains to compile $S=(U_\chi^\dagger\otimes I_L)\,\Sigma\,(U_\chi\otimes I_L)$ in Eq.~\eqref{eq:select}. We discuss $U_\chi$ and $\Sigma$ separately. 
The unitary $U_\chi$ has to spread the particle from the wire $e_0$ over all the ancilla wires with the probabilities in Eq.~\eqref{eq:dyadic-weights}:
\begin{align}\label{eq:chi-amplitudes}
    U_\chi\ket{e_0}=2^{-s/2}\ket{e_0}-2^{-s/2}\ket{e_1}-\sum_{k =2}^{s-1}2^{-k/2}\ket{a_k} +\sum_{k =2}^{2s+1}2^{-k/2}\ket{b_k} - 2^{-(2s+1)/2}\ket{b_*}
\end{align} 
Equation~\eqref{eq:dyadic-weights} constrains only the absolute values of $\chi_{e_0}$, $\chi_{e_1}$ and $\chi_\ell$.
We therefore take the amplitudes on the basis states $\ket{e_1}$, $\ket{a_k}$ and $\ket{b_*}$ to be negative; the reason for this choice will become clear in Fig.~\ref{fig:dyadic-cascade}(b).
All these amplitudes are powers of $1/\sqrt{2}$ up to signs, so they can be reached by splitting the probability in half repeatedly.
We thus use the beam splitter gate
\begin{align}\label{eq:beam-splitter}
    \scalebox{1.1}{%
    \begin{quantikz}[ampersand replacement=\&, align equals at=1.5, row sep={0.56cm,between origins}, column sep=0.30cm]
        \lstick{$a$} \& \gate[style=beamsplitter]{}\orangewire{1.2pt} \& \\
        \lstick{$b$} \& \gate[style=beamsplitter]{} \&
    \end{quantikz}}
    := G_{ab}=e^{i(\pi/8)(X_aY_b-Y_aX_b)}=
    \scalebox{1.1}{%
    \begin{quantikz}[ampersand replacement=\&, align equals at=1.5, row sep={0.56cm,between origins}, column sep=0.30cm]
        \& \paulibox{4pt}{X}\orangewire{1.6pt} \& \paulibox{8.5pt}{--Y}\orangewire{1.6pt} \& \\
        \& \paulibox{4pt}{Y} \& \paulibox{8.5pt}{X} \&
    \end{quantikz}}
\end{align}
to redistribute the amplitude.  
Since $X_aY_b$ commutes with $Y_aX_b$, 
$G_{ab}$ is the product of the two rotations $e^{i(\pi/8)X_aY_b}$ and $e^{-i(\pi/8)Y_aX_b}$, and hence costs $2$ $T$ gates.
The gate $G_{ab}$ does nothing if there is no particle on $a$ and $b$ and moves half of the probability from one wire to the other if the other is empty, see Fig.~\ref{fig:dyadic-cascade}(a).
We thus compile $U_\chi$ into a cascade of beam splitters.

\begin{lemma}[Cost of $U_\chi$]\label{lemma:cost-uchi}
    For $s\geq3$, the unitary $U_\chi$ in Lemma~\ref{lemma:block-encoding} can be chosen such that $T(U_\chi)\leq6s$.
\end{lemma}
\begin{proof}
As visualized in Fig.~\ref{fig:dyadic-cascade}(b),
we first apply $G_{e_0b_*}$, which leaves the probability $1/2$ on each of the wires $e_0$ and $b_*$. 
Then $G_{e_0a_2},\ldots,G_{e_0a_{s-1}}$ halve the probability on $e_0$ step by step and leave $2^{-k}$ on $a_k$, and $G_{e_0e_1}$ splits the remaining $2^{-(s-1)}=2q$ equally between $e_0$ and $e_1$. 
In the same way, $G_{b_*b_2},\ldots,G_{b_*b_{2s+1}}$ leave $2^{-k}$ on $b_k$ and $2^{-(2s+1)}$ on $b_*$. 
This cascade of $1+(s-2)+1+2s=3s$ beam splitters gives the amplitudes required in Eq.~\eqref{eq:chi-amplitudes}. 
By Eq.~\eqref{eq:beam-splitter}, each beam splitter takes $2$ $T$ gates, so the circuit in Fig.~\ref{fig:dyadic-cascade}(b) takes $6s$ $T$ gates in total. Hence $T(U_\chi)\leq6s$.
\end{proof}

\begin{figure}[htbp]
    \centering
    \includegraphics[width=0.84\linewidth]{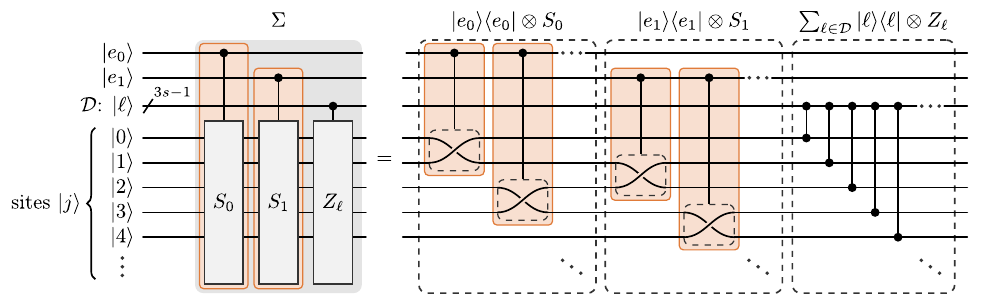}
    \caption{
    The block $\Sigma$ of Fig.~\ref{fig:circuit-M} in the one-hot form. Only the $L-1$ controlled swaps (light orange), compiled in Eq.~\eqref{eq:controlled-swap}, contain $T$ gates. In the last frame, the line to the site $j$ stands for the $CZ$ gates with all $\ell\in\mathcal D$ for which $\sigma_{j,\ell}=-1$.
    }
    \label{fig:controlled-swap}
\end{figure}

Now we discuss the compilation of $\Sigma$.
As given in Eq.~\eqref{eq:select} and shown in Fig.~\ref{fig:circuit-M},
\begin{align}
    \Sigma=\ket{e_0}\!\bra{e_0}\otimes S_0+\ket{e_1}\!\bra{e_1}\otimes S_1+\sum_{\ell\in\mathcal D}\ket{\ell}\!\bra{\ell}\otimes Z_\ell
\end{align}
consists of $S_0$ and $S_1$, controlled by the ancilla qubits $e_0$ and $e_1$, and of one $Z_\ell$ for each $\ell\in\mathcal D$, controlled by the ancilla qubit $\ell$ and acting on the sites.
Since $Z_\ell$ is the product of the Pauli-$Z$ gates on the site wires $j$ with $\sigma_{j,\ell}=-1$ under the one-hot encoding in Eq.~\eqref{eq:onehot_L}, the controlled $Z_\ell$ only need the $CZ$ gates in Fig.~\ref{fig:controlled-swap} and no $T$ gates. 
We therefore only count the $T$ gates of $\ket{e_a}\!\bra{e_a}\otimes S_a$ for $a \in \{0,1\}$.
By Eq.~\eqref{eq:def_S_a}, in the one-hot form of Eq.~\eqref{eq:onehot_L}, where each site $j$ is a wire, the controlled $S_0$ and $S_1$ consist of the controlled swaps in Fig.~\ref{fig:controlled-swap}.

A swap is a Clifford gate, but a controlled swap requires $T$ gates. We again use the beam splitter $G_{ab}$ of Eq.~\eqref{eq:beam-splitter} to realize it. 
Applying the beam splitter twice swaps the two wires up to a sign, while applying it forward and then backward does nothing. Since $G_{ab}^{-1}=Z_aG_{ab}Z_a$, a control qubit $c$ can choose between these two cases by Clifford gates only:
\begin{align}\label{eq:controlled-swap}
    \scalebox{1.1}{%
    \begin{quantikz}[ampersand replacement=\&, align equals at=2, row sep={0.56cm,between origins}, column sep=0.34cm,
        /tikz/commutative diagrams/background color=tlight,
        execute at end picture={%
            \node[fit=(\tikzcdmatrixname-2-2)(\tikzcdmatrixname-3-2),draw,dashed,rounded corners,line width=0.6pt,inner xsep=1pt,inner ysep=4.5pt] (swapbox) {};
            \begin{pgfonlayer}{background}\filldraw[draw=tedge,fill=tlight,line width=0.6pt,rounded corners=2pt]
                ([xshift=-2pt,yshift=-2pt]swapbox.south west) rectangle ([xshift=2pt,yshift=5pt]swapbox.east |- \tikzcdmatrixname-1-2.center);\end{pgfonlayer}
            \draw[line width=0.8pt] (\tikzcdmatrixname-1-2.center) -- (swapbox.north);}]
        \lstick{$c$} \& \control{} \& \\
        \lstick{$a$} \& \permute{2,1} \& \\
        \lstick{$b$} \& \&
    \end{quantikz}}
    =CZ_{c,b}\,CZ_{c,a}\,G_{ab}^{-1}\,CZ_{c,a}\,G_{ab}=
    \raisebox{0pt}[\height][36pt]{\scalebox{1.1}{%
    \begin{quantikz}[ampersand replacement=\&, align equals at=2, row sep={0.56cm,between origins}, column sep=0.36cm,
        execute at end picture={%
            \foreach \x/\y in {2/3,3/4,6/7,7/8}{
                \path (\tikzcdmatrixname-1-\x.center) -- (\tikzcdmatrixname-1-\y.center) coordinate[midway] (top);
                \path (\tikzcdmatrixname-3-\x.center) -- (\tikzcdmatrixname-3-\y.center) coordinate[midway] (bottom);
                \draw[dashed,line width=0.4pt,black!60] ([yshift=6pt]top) -- ([yshift=-7pt]bottom);}}]
        \lstick{$c$} \& \& \ctrl{1} \&[0.14cm] \& \& \&[0.14cm] \ctrl{1} \& \ctrl{2} \& \\
        \lstick{$a$} \& \gate[style=beamsplitter]{}\orangewire{1.2pt} \& \control{} \& \cliffordbox{Z}\gategroup[2,steps=3,background,style={rounded corners,draw=none,fill=black!11,inner xsep=0pt,inner ysep=1pt},label style={label position=below,anchor=north,yshift=-0.09cm}]{$G_{ab}^{-1}$} \& \gate[style=beamsplitter]{}\orangewire{1.2pt} \& \cliffordbox{Z} \& \control{} \& \& \\
        \lstick{$b$} \& \gate[style=beamsplitter]{} \& \& \& \gate[style=beamsplitter]{} \& \& \& \control{} \&
    \end{quantikz}}}
\end{align}
Here $CZ_{c,a}G_{ab}^{-1}CZ_{c,a}G_{ab}$ is $I$ for $c=0$ and $G_{ab}^2$ for $c=1$, and $CZ_{c,b}$ removes the sign of $G_{ab}^2$. For states with at most one particle on $a$ and $b$, this is a controlled swap with $4$ $T$ gates. In our circuits, the control $c$ is always a single ancilla wire.

\begin{lemma}[Cost of $\Sigma$]\label{lemma:cost-sigma}
    For $s\geq3$ and $L\geq2$, the unitary $\Sigma$ in Lemma~\ref{lemma:block-encoding} satisfies $T(\Sigma)\leq4(L-1)$.
\end{lemma}
\begin{proof}
As shown in Fig.~\ref{fig:controlled-swap}, $\Sigma$ consists of $CZ$ gates, which are Clifford gates, and of one controlled swap for each of the $L-1$ pairs of neighboring sites. Since the sites hold a single particle, each controlled swap takes $4$ $T$ gates by Eq.~\eqref{eq:controlled-swap}. Hence $T(\Sigma)\leq4(L-1)$.
\end{proof}

Since $S$ consists of $U_\chi$, $\Sigma$ and $U_\chi^\dagger$, Lemmas~\ref{lemma:cost-uchi} and~\ref{lemma:cost-sigma} give
\begin{align}\label{eq:cost-S}
    T(S)\leq2T(U_\chi)+T(\Sigma)\leq12s+4(L-1).
\end{align}
Combining Lemma~\ref{lemma:cost-reflection} and Eq.~\eqref{eq:cost-S}, the online cost for the parameters $s$ and $L$ is
\begin{align}\label{eq:online-sL}
    T_{\mathrm{online}}=T(M)\leq2T(CR)+T(S)\leq12s+4(L-1),
\end{align}
and Lemma~\ref{lemma:block-to-catalysis} gives the accuracy $2^{-2(s-2)L-2}$. The cost is a sum of a term in $s$ and a term in $L$, while the number of bits is their product. It remains to balance the two for a given accuracy $\varepsilon$.

\begin{theorem}[Theorem~3 of the Letter]\label{thm:upper-bound}
For every angle $\theta$ and every $\eps<1$, there are a unitary Clifford+$T$ circuit with at most $4\sqrt{6\lb}+36$ $T$ gates and a catalyst that implement $e^{i\phi Z}$ exactly, with $|\phi-\theta|\leq\eps$. Hence
\begin{align}
\Tcat(\eps)\leq4\sqrt{6\lb}+36\quad\text{for all }\eps<1,
\label{eq:smtheta}
\end{align}
and, together with the lower bound of the Letter, $\Tcat(\eps)=\Theta\bigl(\sqrt{\lb}\bigr)$.
\end{theorem}
\begin{proof}
For $\eps\geq1/4$, one $T$ gate suffices, since every folded angle $\beta\in[0,\pi/8]$ is within $\pi/16<1/4$ of $0$ or $\pi/8$. For $\eps<1/4$, we take
\begin{align}\label{eq:choice-sL}
    m=\left\lceil\sqrt{\lb/6}\,\right\rceil, \quad s=m+2, \quad L=\left\lceil\frac{\lb}{2m}\right\rceil.
\end{align}
Then $s\geq3$, and $L\geq2$ because $2m<\lb$. Since $2(s-2)L\geq\lb$, Lemma~\ref{lemma:block-to-catalysis} gives the accuracy $\eps$. With $m<\sqrt{\lb/6}+1$ and $L<(1/2)\sqrt{6\lb}+1$, Eq.~\eqref{eq:online-sL} bounds the $T$-count by
\begin{align}
    12s+4(L-1)=12m+4L+20<4\sqrt{6\lb}+36,
\end{align}
which proves the theorem.
\end{proof}

The constant $4\sqrt6$ is not optimized. For Fig.~\LetterScalingFigure{} of the Letter, we use the sharper bound $2\sqrt3\,q^2(3q)^{2(L-1)}$ in Eq.~\eqref{eq:angle-error} and take the best $s$ and $L$ for each $\eps$. The catalyst occupies $3s+L+1$ qubits, for example $24$ at $\eps=10^{-15}$. The $T$-count is then below that of ancilla-free synthesis for $\eps\leq10^{-6}$, but below that of mixed fallback only for $\eps\lesssim10^{-116}$, where the cost of the latter is extrapolated. At practical accuracies, the palindrome words of Sec.~\ref{sm:pauli} are far cheaper.

\subsection{The offline cost}\label{sm:offline-cost}
We now bound the offline cost of preparing the catalyst, again in the one-hot form. By Lemma~\ref{lemma:qubitization}, it is the state
\begin{align}\label{eq:catalyst-state}
    \ket{C_-}=\frac{\ket u+i\ket w}{\sqrt2}
    =\frac{1}{\sqrt2}\left(I+i\,\frac{S-\lambda I}{\sqrt{1-\lambda^2}}\right)\ket{e_0}\ket v, \quad
    \ket v=\sum_{j=0}^{L-1}v_j\ket j,
\end{align}
where $\lambda=\lambda_1(H) \approx \sin \beta$ is the largest eigenvalue of $H$ [Eq.~\eqref{eq:approx_spectrum}] and $\ket v$ is the normalized eigenvector with $H\ket v=\lambda\ket v$. 
Since $-H$ is a 1-dimensional gapped Hamiltonian, its ground state $\ket v$ has a finite correlation length.
This means that $\ket{e_0}\ket v$ is localized and can be approximated by truncating to only a few sites. 

However, the operator that acts on $\ket{u} := \ket{e_0}\ket v$ in Eq.~\eqref{eq:catalyst-state} is not unitary for $\lambda\neq0$.
To obtain $\ket{C_-}$ with a unitary, we take $\alpha=\arcsin \left(1/{\sqrt{2(1-\lambda^2)}}\right)$ and calculate
\begin{align}
    e^{i \alpha S} \ket{u} &=\cos\alpha\ket u+i(\sin\alpha) S\ket u =(\cos\alpha+i\lambda\sin\alpha)\ket u +i\sqrt{1 - \lambda^2}\sin\alpha\ket w \\
    &= \frac{\sqrt{2}(\cos\alpha+i\lambda\sin\alpha)\ket u+i\ket w}{\sqrt2}:= \frac{e^{i \phi}\ket u+i\ket w}{\sqrt2}.
\end{align}
Here in the second equality we use Eq.~\eqref{eq:def_w_C} and in the last equality, we use the fact that $\cos^2\alpha+\lambda^2\sin^2\alpha = 1 + (\lambda^2 - 1)\sin^2\alpha = 1/2$, so that $\sqrt{2}(\cos\alpha+i\lambda\sin\alpha)$ is a phase factor $e^{i \phi}$.
The unitary $e^{i \alpha S}$ thus takes $\ket{u}$ to $\ket{C_-}$ up to the phase $e^{i\phi}$ of the first term.
Recall from the proof of Lemma~\ref{lemma:qubitization} that $\Pi = \ket{e_0}\!\bra{e_0} \otimes I_L$ satisfies $\Pi\ket{u} = \ket{u}$ and $\Pi \ket{w} = 0$. This gives a simple way to prepare $\ket{C_-}$:
\begin{align}
    \ket{C_-} = e^{-i\phi \Pi} e^{i \alpha S} \ket{e_0}\ket v.
\end{align}
In the following, we discuss separately how to prepare the ground state $\ket{v}$ and how to implement $e^{-i\phi \Pi}$ and $e^{i \alpha S}$ in the one-hot encoding of Eqs.~\eqref{eq:onehot_L}--\eqref{eq:onehot_ab}.

To prepare the ground state $\ket v$ of $-H$, we first show that it is localized at the site $0$.

\begin{lemma}[Localization]\label{lemma:localization}
The unit eigenvector $\ket v$ can be chosen such that $v_j>0$ and $v_{j+1}<3q\,v_j$ for all $j$.
\end{lemma}
\begin{proof}
The unit vector $\ket v$ maximizes $\bra vH\ket v=\sum_jd_jv_j^2+2q\sum_jv_jv_{j+1}$. Since $q>0$, replacing every $v_j$ by $|v_j|$ does not decrease this sum, so we can choose $v_j\geq0$. If $v_j=0$ for some $j$, the row $j$ of $H\ket v=\lambda\ket v$ gives $v_{j-1}=v_{j+1}=0$, and repeating this gives $\ket v=0$. Hence $v_j>0$ for all $j$.
Let $\rho_j=v_{j+1}/v_j$ for $0\leq j\leq L-2$. The rows $0$ and $j\geq1$ of $H\ket v=\lambda\ket v$ read
\begin{align}
    q\rho_0=\lambda-d_0, \quad q\rho_j=\lambda-d_j-{q}/{\rho_{j-1}}.
\end{align}
By Eq.~\eqref{eq:tri_terms}, $x-d_0=p_0$ and $x-d_j=p_j+q^2/p_{j-1}$. Since $\lambda<x$, the first equation gives $q\rho_0<p_0$. If $\rho_{j-1}<p_{j-1}/q$, the second one gives $q\rho_j<x-d_j-q^2/p_{j-1}=p_j$. Hence $\rho_j<p_j/q<3q$ for all $j$, where we use $p_j<3q^2$.
\end{proof}

Repeating $v_{j+1}<3q\,v_j$ gives $v_{j+k}\leq(3q)^kv_j$. The probability of finding the site particle of $\ket v$ outside the first $k$ sites is thus
\begin{align}\label{eq:reference-tail}
    t_k:=\sum_{j=k}^{L-1}v_j^2\leq(3q)^{2k}\sum_{j=0}^{L-1-k}v_j^2\leq(3q)^{2k}.
\end{align}
We therefore only prepare the normalized restriction of $\ket v$ to the first $k$ sites,
\begin{align}\label{eq:truncated-state}
    \ket{v_k}=\sum_{j=0}^{k-1}\widetilde v_j\ket j, \quad \widetilde v_j=\frac{v_j}{\sqrt{1-t_k}},
\end{align}
whose distance to $\ket v$ is $\sqrt{2-2\sqrt{1-t_k}}\leq\sqrt{2t_k}$.
The amplitudes $v_j/\sqrt{1 - t_k}$ are not proportional to $2^{-j/2}$, so splitting the amplitude from site to site would require $k-1$ general angles.
With ordinary synthesis, e.g., with $3\log_2(1/\epsilon)+O(\log\log(1/\epsilon))$ $T$ gates per rotation without ancillas~\cite{RossSelinger2016}, this would take $O(k\log(1/\delta))$ $T$ gates.
We instead write the amplitudes $\widetilde v_j$ in binary digits, like the diagonal entries of $H$ in Lemma~\ref{lemma:signs}. 

\begin{figure}[htbp]
    \centering
    \includegraphics[width=\linewidth]{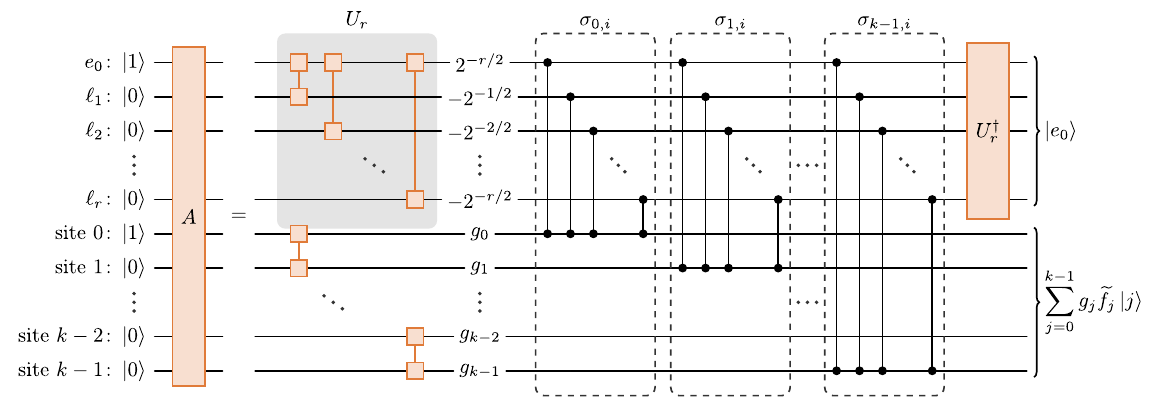}
    \caption{
    The unitary $A$ on the ancilla particle, which starts on $e_0$, and the site particle, which starts on the site $0$. The amplitudes after the beam splitters are written on the wires. Dashed frames: the $CZ$ gate between $\ell_i$ and the site $j$ is applied if $\sigma_{j,i}=-1$ in Eq.~\eqref{eq:amplitude-digits}, where $\ell_0=e_0$. Right: the part of the output with the ancilla particle on $e_0$ [Eq.~\eqref{eq:amplitude-encoding}].
    }
    \label{fig:ground-state-circuit}
\end{figure}

We first split off a factor that the beam splitters $G_{ab}$ in Eq.~\eqref{eq:beam-splitter} can prepare. If the site particle starts on the site $0$, the beam splitters $G_{0,1},G_{1,2},\ldots,G_{k-2,k-1}$ halve the probability from site to site and prepare the state
\begin{align}\label{eq:site-amplitudes}
    \sum_{j=0}^{k-1}g_j\ket j, \quad |g_j|=2^{-(j+1)/2}\ \text{for}\ j<k-1, \quad |g_{k-1}|=2^{-(k-1)/2}.
\end{align}
See Figure~\ref{fig:ground-state-circuit}.
These amplitudes decay more slowly than those of $\ket{v_k}$: Lemma~\ref{lemma:localization} gives $\widetilde v_j\leq(3q)^j\leq2^{-j}\leq2|g_j|$. We can thus write
\begin{align}\label{eq:amplitude-ratio}
    \widetilde v_j=2g_jf_j \quad\text{with}\quad |f_j|\leq1.
\end{align}
We then expand the remaining factor $f_j$ in binary digits, as in the proof of Lemma~\ref{lemma:signs}. Let $\tau_j=+1$ if $g_j>0$ and $\tau_j=-1$ otherwise.
Since $\widetilde v_j>0$, we have $f_j=\tau_j|f_j|$.
Let $y_j=(1-|f_j|)/2$. Since $|f_j|\leq1$, we have $0\leq y_j\leq1/2$. 
There is thus an approximation $\widetilde y_j$ with $|y_j-\widetilde y_j|\leq2^{-(r+1)}$ and the expansion
\begin{align}
    \widetilde y_j=\sum_{i=1}^{r}c_{j,i}2^{-i}, \quad c_{j,i}\in\{0,1\}.
\end{align}
We set $\sigma_{j,i}=\tau_j(-1)^{c_{j,i}}$ for $i\geq1$ and $\sigma_{j,0}=\tau_j$. Since $(-1)^c=1-2c$ for $c\in\{0,1\}$ and $2^{-r}+\sum_{i=1}^{r}2^{-i}=1$, we conclude that
\begin{align}\label{eq:amplitude-digits}
    \widetilde f_j:={}&2^{-r}\sigma_{j,0}+\sum_{i=1}^{r}2^{-i}\sigma_{j,i}
    =2^{-r}\tau_j+\sum_{i=1}^{r}2^{-i}\tau_j(1-2c_{j,i})\\
    ={}&\tau_j\left[2^{-r}+\sum_{i=1}^{r}2^{-i}-2\sum_{i=1}^{r}c_{j,i}2^{-i}\right]
    =\tau_j(1-2\widetilde y_j).
\end{align}
Since $|f_j|=1-2y_j$ and $|\tau_j|=1$, the rounding error is
\begin{align}\label{eq:amplitude-rounding}
    |f_j-\widetilde f_j|&=\left|\tau_j(1-2y_j)-\tau_j(1-2\widetilde y_j)\right|
    =2|y_j-\widetilde y_j|\leq2\cdot2^{-(r+1)}=2^{-r}.
\end{align}
We thus design the circuit $A$ in Fig.~\ref{fig:ground-state-circuit}. The ancilla particle starts on $e_0$ and the site particle on the site $0$. Let $U_r$ be the cascade of the beam splitters $G_{e_0\ell_1},\ldots,G_{e_0\ell_r}$. The three steps of the circuit then give
\begin{align}\label{eq:circuit-A-states}
    \ket{e_0}\ket0
    &\xrightarrow{\;U_r,\,G_{0,1},\ldots,G_{k-2,k-1}\;}
    \left(2^{-r/2}\ket{e_0}-\sum_{i=1}^{r}2^{-i/2}\ket{\ell_i}\right)\sum_{j=0}^{k-1}g_j\ket j\\
    &\xrightarrow{\;CZ\;}
    \sum_{j=0}^{k-1}g_j\left(2^{-r/2}\sigma_{j,0}\ket{e_0}-\sum_{i=1}^{r}2^{-i/2}\sigma_{j,i}\ket{\ell_i}\right)\ket j \xrightarrow{\;U_r^\dagger\;}
    \sum_{j=0}^{k-1}g_j\left(\widetilde f_j\ket{e_0}+\ket{{\perp}_j}\right)\ket j,
\end{align}
where $\ket{{\perp}_j}$ is an unnormalized state of the ancilla particle on the wires $\ell_1,\ldots,\ell_r$. The amplitude on $e_0$ in the last step is the overlap with $U_r\ket{e_0}=2^{-r/2}\ket{e_0}-\sum_{i=1}^{r}2^{-i/2}\ket{\ell_i}$, i.e., $2^{-r}\sigma_{j,0}+\sum_{i=1}^{r}2^{-i}\sigma_{j,i}=\widetilde f_j$. The projector $\Pi=\ket{e_0}\!\bra{e_0}\otimes I_L$ keeps the part
\begin{align}\label{eq:amplitude-encoding}
    \Pi A\ket{e_0}\ket0=\ket{e_0}\sum_{j=0}^{k-1}g_j\widetilde f_j\ket j.
\end{align}
This state approximates $\ket{e_0}\sum_{j=0}^{k-1}g_jf_j\ket j=\frac12\ket{e_0}\ket{v_k}$, whose norm is $1/2 = \sin(\pi/6)$. 
One round of amplitude amplification~\cite{Brassard2002} triples this angle and thus turns the amplitude into $\sin(\pi/2)=1$, without a measurement.

\begin{figure}[htbp]
    \centering
    \includegraphics[width=\linewidth]{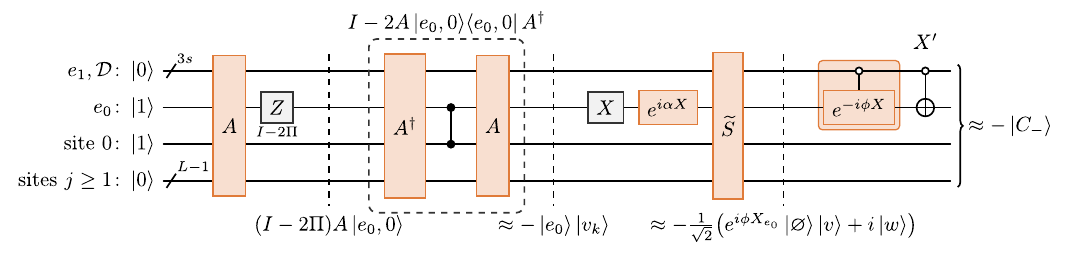}
    \caption{
    The preparation of the catalyst. Up to the second dashed line: the circuit $G$ that prepares the ground state with the unitary $A$ of Fig.~\ref{fig:ground-state-circuit}, whose wires $\ell_1,\ldots,\ell_r$ are among $e_1$ and $\mathcal D$. Here $\ket{e_0,0}=\ket{e_0}\ket0$. After it: from the ground state to the catalyst with the truncated $S$ of Lemma~\ref{lemma:truncated-S}, where $\ket\varnothing$ is the empty ancilla register. Open circles: the gate acts if these wires are empty. Only the light orange gates contain $T$ gates.
    }
    \label{fig:offline-circuit}
\end{figure}

\begin{lemma}[Preparing the ground state]\label{lemma:ground-state}
For $r\geq2$, the circuit $G := (A\,CZ_{e_0,0}\,A^\dagger)\,Z_{e_0}\,A$ in Fig.~\ref{fig:offline-circuit}
takes $\ket{e_0}\ket0$ to $-\ket{e_0}\ket{v_k}$ up to an error of $7\cdot2^{-r}$ in norm. It contains $12r+6(k-1)$ $T$ gates.
\end{lemma}
\begin{proof}
On the one-hot states, the wire $e_0$ is in $\ket1$ exactly if the ancilla particle is on $e_0$, so $Z_{e_0}=I-2\Pi$. The gate $CZ_{e_0,0}$ only changes the sign of $\ket{e_0,0}:=\ket{e_0}\ket0$, so the dashed frame in Fig.~\ref{fig:offline-circuit} is the reflection $I-2A\ket{e_0,0}\!\bra{e_0,0}A^\dagger$. With $p:=\left\|\Pi A\ket{e_0,0}\right\|^2$, the output is
\begin{align}\label{eq:amplified-state}
    G\ket{e_0,0}&=\left(I-2A\ket{e_0,0}\!\bra{e_0,0}A^\dagger\right)(I-2\Pi)A\ket{e_0,0}\\
    &=(I-2\Pi)A\ket{e_0,0}-2(1-2p)A\ket{e_0,0}\\
    &=-2\Pi A\ket{e_0,0}-(1-4p)A\ket{e_0,0}.
\end{align}
We show that the first term is close to $-\ket{e_0}\ket{v_k}$ and the second one is small. Let $\ket\eta:=\sum_{j=0}^{k-1}2g_j(\widetilde f_j-f_j)\ket j$ be the rounding error. Since $\ket{v_k}=\sum_{j=0}^{k-1}2g_jf_j\ket j$, Eq.~\eqref{eq:amplitude-encoding} reads $2\Pi A\ket{e_0,0}=\ket{e_0}(\ket{v_k}+\ket\eta)$.
By $|\widetilde f_j-f_j|\leq2^{-r}$ in Eq.~\eqref{eq:amplitude-rounding} and $\sum_jg_j^2=1$, we have $\|\ket\eta\|^2=4\sum_jg_j^2(\widetilde f_j-f_j)^2\leq4\cdot4^{-r}$, i.e., $\|\ket\eta\|\leq2\cdot2^{-r}$. With $r\geq2$, we conclude
\begin{align}
    &|1-4p|=\left|1-\left\|\ket{v_k}+\ket\eta\right\|^2\right|=\left|2\braket{v_k}{\eta}+\braket\eta\eta\right| \leq2\|\ket\eta\|+\|\ket\eta\|^2\leq4\cdot2^{-r}+4\cdot4^{-r}\leq5\cdot2^{-r},\\
    &\left\|G\ket{e_0,0}+\ket{e_0}\ket{v_k}\right\|
    =\left\|\ket{e_0}\ket\eta+(1-4p)A\ket{e_0,0}\right\| \leq\|\ket\eta\|+|1-4p|\leq7\cdot2^{-r}.
\end{align}
The circuit $G$ uses $A$ or $A^\dagger$ three times, each with $2r+k-1$ beam splitters of $2$ $T$ gates.
\end{proof}

It remains to implement $e^{i\alpha S}$ and $e^{-i\phi\Pi}$ on $\ket u=\ket{e_0}\ket v$, where
\begin{align}
    \alpha=\arcsin \left(1/{\sqrt{2(1-\lambda^2)}}\right), \quad \phi = \arg\left(\sqrt{2}(\cos\alpha+i\lambda\sin\alpha)\right).
\end{align} 
The gates after $G$ in Fig.~\ref{fig:offline-circuit} implement both at once with a single use of $S$, which is truncated to $\widetilde S$ in Lemma~\ref{lemma:truncated-S} to save $T$ gates. They use that $S$ does nothing if the ancilla register is empty: the beam splitters have no particle to move, and the $CZ$ gates and the controlled swaps in Eq.~\eqref{eq:controlled-swap} are not activated. We denote the empty ancilla register by $\ket\varnothing$. The gate $X_{e_0}$ after $G$ removes the ancilla particle and thus takes $\ket{e_0}\ket v$ to $\ket\varnothing\ket v$.

\begin{lemma}[From the ground state to the catalyst]\label{lemma:ground-to-catalyst}
With $S$ in place of $\widetilde S$, the remaining gates in Fig.~\ref{fig:offline-circuit} take $\ket\varnothing\ket v$ exactly to the catalyst,
\begin{align}\label{eq:catalyst-circuit}
    \ket{C_-}=X'\,e^{-i\frac\phi2X_{e_0}(I+Z')}\,S\,e^{i\alpha X_{e_0}}\ket\varnothing\ket v.
\end{align}
Here $Z'$ is the product of the Pauli $Z$ operators on the wires $e_1$ and $\ell\in\mathcal D$, and $X'$ consists of $X_{e_0}$ and the CNOT gates from these wires to $e_0$.
\end{lemma}
\begin{proof}
The gate $e^{i\alpha X_{e_0}}$ puts a particle on $e_0$ with the amplitude $i\sin\alpha$, which gives $\cos\alpha\ket\varnothing\ket v+i\sin\alpha\ket u$. The gate $S$ only acts on the second term. By Eq.~\eqref{eq:S_on_uw}, the state after $S$ is
\begin{align}
    \cos\alpha\ket\varnothing\ket v+i\sin\alpha\,S\ket u
    &=\left(\cos\alpha\ket\varnothing+i\lambda\sin\alpha\ket{e_0}\right)\ket v+i\sqrt{1-\lambda^2}\sin\alpha\ket w =\frac{1}{\sqrt2}\left(e^{i\phi X_{e_0}}\ket\varnothing\ket v+i\ket w\right).
\end{align}
Here we use $\sqrt{1-\lambda^2}\sin\alpha=1/\sqrt2$, $e^{i\phi}=\sqrt2(\cos\alpha+i\lambda\sin\alpha)$ and $e^{i\phi X_{e_0}}\ket\varnothing=\cos\phi\ket\varnothing+i\sin\phi\ket{e_0}$.

The last two gates only act if the wires $e_1$ and $\ell\in\mathcal D$ are empty: a particle on these wires gives $Z'=-1$, and then the $X_{e_0}$ and the CNOT gate in $X'$ cancel. In the first term, these wires are empty. The rotation $e^{-i\phi X_{e_0}}$ thus takes $e^{i\phi X_{e_0}}\ket\varnothing$ back to $\ket\varnothing$, and $X'$ puts the particle on $e_0$, which gives $\ket u$. In the second term, the particle is on one of these wires since $\Pi\ket w=0$, so $\ket w$ does not change. The result is $(\ket u+i\ket w)/\sqrt2=\ket{C_-}$.
\end{proof}

The rotation $e^{-i(\phi/2)X_{e_0}(I+Z')}$ is the product of the commuting Pauli rotations $e^{-i(\phi/2)X_{e_0}}$ and $e^{-i(\phi/2)X_{e_0}Z'}$. Together with $e^{i\alpha X_{e_0}}$, these are the only gates of the preparation that have to be synthesized approximately.

\begin{figure}[htbp]
    \centering
    \includegraphics[width=0.76\linewidth]{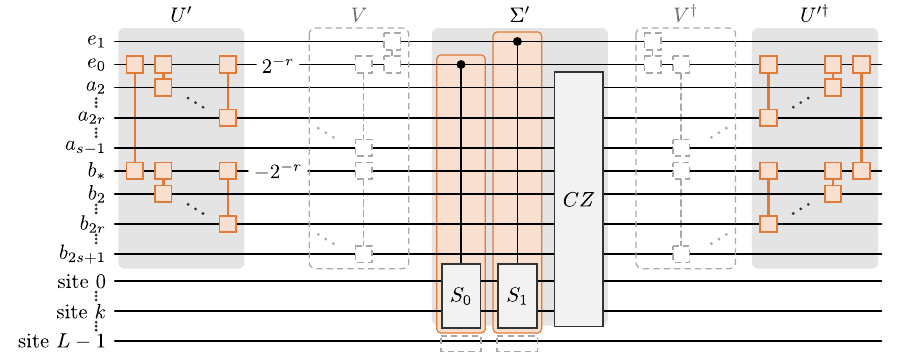}
    \caption{
    The truncated $S$. Omitting the dashed gray gates of $S=U_\chi^\dagger\Sigma U_\chi$ leaves $\widetilde S=U'^\dagger\Sigma'U'$. The amplitudes after $U'$ are written on the wires $e_0$ and $b_*$ for the input $\ket{e_0}$. The box $CZ$ stands for the $CZ$ gates in Fig.~\ref{fig:controlled-swap}. Drawn for $s>2r+1$.
    }
    \label{fig:truncated-S}
\end{figure}

The exact $S$ contains up to $12s+4(L-1)$ $T$ gates by Eq.~\eqref{eq:cost-S}, which grows with $\log(1/\eps)$. In the preparation, however, $S$ only acts once and on the known state $\ket{e_0}\ket{v_k}$. We can thus omit the gates that hardly change this state, as shown in Fig.~\ref{fig:truncated-S}.

\begin{lemma}[Truncated $S$]\label{lemma:truncated-S}
For $r\geq2$, omitting gates of $S$ gives a unitary $\widetilde S$ with at most $\min\{12s,16r-4\}+4k$ $T$ gates and
\begin{align}
    \left\|(\widetilde S-S)\ket{e_0}\ket{v_k}\right\|\leq2\sqrt2\cdot2^{-r}.
\end{align}
Like $S$, it does nothing if the ancilla register is empty.
\end{lemma}
\begin{proof}
Figure~\ref{fig:truncated-S} shows $S=U_\chi^\dagger\Sigma U_\chi$ with $U_\chi=VU'$. We omit the dashed gray gates and set $\widetilde S:=U'^\dagger\Sigma'U'$.

In $\Sigma$, these gates are the swaps of the sites $j$ and $j+1$ with $j\geq k$. They do nothing here, since $\ket{v_k}$ only occupies the first $k$ sites. The remaining swaps contain at most $4k$ $T$ gates.

In $U_\chi$, these gates are the beam splitters $V$ that split a probability of at most $4^{-r}$. Every beam splitter halves the probability on $e_0$ or $b_*$, so at most $4r-1$ of the $3s$ beam splitters remain in $U'$. With $2$ $T$ gates each, $U'$ and $U'^\dagger$ contain at most $\min\{12s,16r-4\}$ $T$ gates.

Since $\Sigma'$ does not move the ancilla particle, $V$ and $V^\dagger$ cancel unless this particle is on a wire on which $V$ acts. After $U'$, the only such wires with a particle are $e_0$ and $b_*$, each with a probability of at most $4^{-r}$. The error is thus at most $2\sqrt{2\cdot4^{-r}}=2\sqrt2\cdot2^{-r}$.
\end{proof}

\begin{lemma}[Offline cost]\label{lemma:offline-cost}
For $0<\delta\leq1/10$, the circuit in Fig.~\ref{fig:offline-circuit} prepares the catalyst $\ket{C_-}$ without measurements, with an infidelity of at most $\delta$ and
\begin{align}\label{eq:offline-cost}
    T_{\mathrm{offline}}(\delta)=O\left(\log(1/\delta)\right).
\end{align}
The constant does not depend on $s$ and $L$, i.e., on the accuracy $\eps$ of the rotations.
\end{lemma}
\begin{proof}
Up to a global phase, it suffices to prepare $\ket{C_-}$ with an error of at most $\sqrt\delta$ in norm, since unit vectors satisfy $1-|\braket{a}{b}|^2\leq\|\ket a-\ket b\|^2$. We follow the circuit in Fig.~\ref{fig:offline-circuit} from left to right. All gates are unitary, so the errors along the circuit add up.

The circuit $G$ first prepares the ground state on the first $k$ sites. We take the smallest $k\leq L$ with $t_k\leq\delta/32$, where $t_L=0$, so that $\ket{v_k}$ differs from $\ket v$ by at most $\sqrt{2t_k}\leq\sqrt\delta/4$. By Eq.~\eqref{eq:reference-tail} and $3q\leq3/8$, this only needs $k=O(\log(1/\delta))$ sites. With $r=\lceil\log_2(20/\sqrt\delta)\rceil$ digits, $G$ reaches $-\ket{e_0}\ket{v_k}$ up to an error of $7\cdot2^{-r}$ by Lemma~\ref{lemma:ground-state}. The gates $X_{e_0}$ and $e^{i\alpha X_{e_0}}$ then empty the ancilla register and put the particle back with the amplitude $i\sin\alpha$. On this state, $\widetilde S$ acts like $S$ up to an error of $2\sqrt2\cdot2^{-r}$ by Lemma~\ref{lemma:truncated-S}. The errors of $G$ and $\widetilde S$ add up to less than $10\cdot2^{-r}\leq\sqrt\delta/2$. With the exact $S$ and $\ket v$, the last two gates would complete the catalyst $\ket{C_-}$ without any further error by Lemma~\ref{lemma:ground-to-catalyst}. It remains to synthesize the three rotations in Eq.~\eqref{eq:catalyst-circuit}, which we do without a catalyst and with an error of $\sqrt\delta/12$ each. The total error is thus at most $\sqrt\delta/4+\sqrt\delta/2+3\cdot\sqrt\delta/12=\sqrt\delta$.

Along the circuit, we count
\begin{align}\label{eq:offline-count}
    T_{\mathrm{offline}}(\delta)\leq\underbrace{12r+6(k-1)}_{G}+\underbrace{\min\{12s,16r-4\}+4k}_{\widetilde S}+\underbrace{3\,T_{\mathrm{rot}}(\sqrt\delta/12)}_{\text{rotations}}
\end{align}
$T$ gates. Since $r$, $k$ and $T_{\mathrm{rot}}(\sqrt\delta/12)$~\cite{RossSelinger2016} are $O(\log(1/\delta))$, this proves the lemma.
\end{proof}

The preparation only uses the $3s+L+1$ qubits of the catalyst as long as $r\leq3s$, i.e., for $\delta\geq400\cdot2^{-6s}$. For smaller $\delta$, the cascade $U_r$ needs $r-3s$ further qubits, which start in $\ket0$ and return to it up to the error in the proof. For example, $\varepsilon=2^{-30}$ with $(s,L)=(4,6)$ and $\delta=10^{-2}$ lead to $r=8$, $k\leq3$ and about $240$ $T$ gates, with $T_{\mathrm{rot}}$ from the same fit as in Eq.~\eqref{eq:word-offline}. For $N$ rotations with a shared catalyst, the $T$-count per rotation is
\begin{align}
    T_{\mathrm{online}}+\frac{T_{\mathrm{offline}}(\delta)}{N}
    \leq12s+4(L-1)+O\left(\frac{\log(1/\delta)}{N}\right).
\end{align}
We do not optimize the constants of the offline cost here.

\paragraph{Further improvements.}
The construction from tight-binding chains can be optimized further.
For example, the decomposition of $\widetilde d_j = \sum_{\ell\in\mathcal D}w_\ell\sigma_{j,\ell}$ in Lemma~\ref{lemma:signs} may need fewer labels $\ell \in \mathcal D$ if one uses that every non-negative integer is a sum of four squares. 
This may reduce the size of the catalyst from $\Theta\left(\sqrt{\log (1/\varepsilon)}\right)$ to $O\left(\log \log (1/\varepsilon)\right)$ qubits for the target accuracy $\varepsilon$, at the cost of a more complex online circuit.

\bibliography{references}